\documentclass[sigconf,nonacm]{acmart}
\usepackage{enumitem}
\usepackage{tikz}
\usetikzlibrary{positioning}
\usepackage{colortbl}
\usepackage{tabularx}
\usepackage{subcaption}
\usepackage[most]{tcolorbox}
\usepackage[ruled,vlined,linesnumbered]{algorithm2e}
\usepackage{needspace}
\usepackage{placeins}
\usepackage{xurl}
\graphicspath{{./}}
\makeatletter\let\paragraph\noindentparagraph\let\ACM@origparagraph\noindentparagraph\makeatother
\setlist{itemsep=1pt,topsep=2pt,leftmargin=1.1em,labelsep=0.4em}
\definecolor{offblack}{HTML}{222222}
\definecolor{machinesilver}{HTML}{ABC2D7}
\definecolor{machinebright}{HTML}{DAE1E8}
\definecolor{computeblue}{HTML}{0052CC}
\definecolor{computebright}{HTML}{0663FC}
\definecolor{touchgrass}{HTML}{0D7F57}
\definecolor{grounded}{HTML}{7E562B}
\definecolor{rainyday}{HTML}{477584}
\definecolor{mandarin}{HTML}{E14923}
\colorlet{crawler}{computebright}
\colorlet{googlebot}{touchgrass}
\arrayrulecolor{machinesilver}

\newcommand{\teaserbar}[4]{%
  \node[anchor=east] at (-0.15,#1+0.2) {#4};
  \fill[#3] (0,#1) rectangle ({#2*10/\teaserMax},#1+0.4);
  \node[anchor=west] at ({#2*10/\teaserMax+0.08},#1+0.2) {#2 days};}
\newcommand{\timerow}[2]{#1 & \csname acc#2\endcsname
  & \csname tblTime#2\endcsname{} {\scriptsize [\csname tblTimeLo#2\endcsname, \csname tblTimeHi#2\endcsname]}
  & \csname timeGoogle#2\endcsname{} {\scriptsize [\csname timeGoogleLo#2\endcsname, \csname timeGoogleHi#2\endcsname]}
  & \csname ratio#2\endcsname{} {\scriptsize [\csname ratioLo#2\endcsname, \csname ratioHi#2\endcsname]}
  & \csname slower#2\endcsname{} of \csname decided#2\endcsname{} {\scriptsize (\csname slowerPct#2\endcsname\%)}
  & \csname pSign#2\endcsname & \csname pBoot#2\endcsname
  & \csname oneMonth#2\endcsname & \csname oneMonthGoogle#2\endcsname \\}
\IfFileExists{generated/numbers.tex}{

\newcommand{\robQueryKeysShift}{4}
\newcommand{\nMonths}{24}
\newcommand{\periodStart}{November 2024}
\newcommand{\periodEnd}{October 2026}
\newcommand{\followedTo}{31 October 2026}

\newcommand{\nActiveAll}{2,633}

\newcommand{\nPagesCrawlers}{3.8}
\newcommand{\nPagesGoogle}{1.7}
\newcommand{\curveDays}{90}

\newcommand{\pooledLastMonth}{July 2026}
\newcommand{\nPooledMonths}{21}
\newcommand{\edgeEnd}{22 November 2026}
\newcommand{\typeCoverage}{64}
\newcommand{\typeAccounts}{1,185}
\newcommand{\sizePagesQone}{1,242}
\newcommand{\sizePagesQtwo}{7,264}
\newcommand{\robNewPagesGoogleMin}{21}
\newcommand{\robNewPagesGoogleMax}{28}
\newcommand{\timeMetaExternalAgent}{6}

\newcommand{\timeGoogleMetaExternalAgent}{13}

\newcommand{\ratioMetaExternalAgent}{0.5}
\newcommand{\ratioLoMetaExternalAgent}{0.4}
\newcommand{\ratioHiMetaExternalAgent}{0.6}

\newcommand{\slowerPctMetaExternalAgent}{41}

\newcommand{\robReqTwoThousandRatioMetaExternalAgent}{0.5}

\newcommand{\robReqFiveThousandRatioMetaExternalAgent}{0.4}

\newcommand{\robPagesThreeHundredRatioMetaExternalAgent}{0.5}

\newcommand{\robPagesThousandRatioMetaExternalAgent}{0.6}

\newcommand{\robFirstMonthRatioMetaExternalAgent}{0.8}

\newcommand{\robAccountHundredThousandRatioMetaExternalAgent}{0.5}

\newcommand{\robNewPagesRatioMetaExternalAgent}{3.8}

\newcommand{\robReqFiveHundredRatioMetaExternalAgent}{0.6}

\newcommand{\robTwoXXRatioMetaExternalAgent}{0.5}

\newcommand{\robQueryKeysRatioMetaExternalAgent}{0.5}

\newcommand{\timeChatGPTUser}{10}
\newcommand{\timeLoChatGPTUser}{9}
\newcommand{\timeHiChatGPTUser}{11}
\newcommand{\timeGoogleChatGPTUser}{13}

\newcommand{\accChatGPTUser}{620}

\newcommand{\ratioChatGPTUser}{0.8}
\newcommand{\ratioLoChatGPTUser}{0.7}
\newcommand{\ratioHiChatGPTUser}{0.9}

\newcommand{\slowerPctChatGPTUser}{41}

\newcommand{\pSignTextChatGPTUser}{$p < 0.001$}

\newcommand{\robReqTwoThousandRatioChatGPTUser}{0.8}

\newcommand{\robReqFiveThousandRatioChatGPTUser}{0.7}

\newcommand{\robPagesThreeHundredRatioChatGPTUser}{0.8}

\newcommand{\robPagesThousandRatioChatGPTUser}{0.8}

\newcommand{\robFirstMonthRatioChatGPTUser}{0.7}

\newcommand{\robAccountHundredThousandRatioChatGPTUser}{0.9}

\newcommand{\robNewPagesRatioChatGPTUser}{2.0}

\newcommand{\robReqFiveHundredRatioChatGPTUser}{0.8}

\newcommand{\robTwoXXRatioChatGPTUser}{0.8}

\newcommand{\robQueryKeysRatioChatGPTUser}{0.8}

\newcommand{\timeAmazonbot}{15}

\newcommand{\ratioLoAmazonbot}{0.9}
\newcommand{\ratioHiAmazonbot}{1.9}

\newcommand{\slowerPctAmazonbot}{57}

\newcommand{\pSignTextAmazonbot}{$p = 0.0051$}

\newcommand{\hazardPeakDayAmazonbot}{7}
\newcommand{\hazardPeakAmazonbot}{23.5}
\newcommand{\hazardSecondDayAmazonbot}{31}
\newcommand{\hazardSecondAmazonbot}{18.2}

\newcommand{\timeOAISearchBot}{28}
\newcommand{\timeLoOAISearchBot}{26}
\newcommand{\timeHiOAISearchBot}{31}
\newcommand{\timeGoogleOAISearchBot}{13}

\newcommand{\accOAISearchBot}{475}

\newcommand{\ratioOAISearchBot}{2.2}
\newcommand{\ratioLoOAISearchBot}{1.9}
\newcommand{\ratioHiOAISearchBot}{2.5}

\newcommand{\slowerOAISearchBot}{355}
\newcommand{\decidedOAISearchBot}{422}
\newcommand{\slowerPctOAISearchBot}{84}

\newcommand{\pSignTextOAISearchBot}{$p < 0.001$}
\newcommand{\accQtwentyfiveOAISearchBot}{1.3}
\newcommand{\accQfiftyOAISearchBot}{2.7}
\newcommand{\accQseventyfiveOAISearchBot}{6.7}
\newcommand{\sizeSmallOAISearchBot}{20}
\newcommand{\sizeSmallGoogleOAISearchBot}{11}

\newcommand{\sizeLargeOAISearchBot}{36}
\newcommand{\sizeLargeGoogleOAISearchBot}{17}

\newcommand{\typeEcommerceOAISearchBot}{27}
\newcommand{\typeEcommerceGoogleOAISearchBot}{7}
\newcommand{\typeEcommerceRatioOAISearchBot}{3.9}

\newcommand{\typePublisherOAISearchBot}{26}
\newcommand{\typePublisherGoogleOAISearchBot}{25}

\newcommand{\typeNOAISearchBot}{9}
\newcommand{\typeSlowerOAISearchBot}{7}

\newcommand{\timeQoneOAISearchBot}{15}
\newcommand{\timeQthreeOAISearchBot}{over 90}
\newcommand{\timeGoogleQoneOAISearchBot}{4}
\newcommand{\timeGoogleQthreeOAISearchBot}{33}
\newcommand{\spoofBreakevenOAISearchBot}{59}

\newcommand{\robReqTwoThousandRatioOAISearchBot}{2.2}

\newcommand{\robReqFiveThousandRatioOAISearchBot}{2.2}

\newcommand{\robPagesThreeHundredRatioOAISearchBot}{2.2}

\newcommand{\robPagesThousandRatioOAISearchBot}{2.3}

\newcommand{\robFirstMonthRatioOAISearchBot}{2.4}

\newcommand{\robAccountHundredThousandRatioOAISearchBot}{2.3}

\newcommand{\robNewPagesRatioOAISearchBot}{3.0}

\newcommand{\robReqFiveHundredRatioOAISearchBot}{2.2}

\newcommand{\robTwoXXRatioOAISearchBot}{2.3}

\newcommand{\robQueryKeysRatioOAISearchBot}{2.2}

\newcommand{\robRatioMinOAISearchBot}{2.2}
\newcommand{\robRatioMaxOAISearchBot}{2.4}
\newcommand{\typeNineEcommerceRatioOAISearchBot}{3.7}

\newcommand{\funnelPairedShareOAISearchBot}{95}

\newcommand{\nonTwoxxAllOAISearchBot}{9.7}

\newcommand{\halfNOAISearchBot}{4}
\newcommand{\halfSlowerOAISearchBot}{4}
\newcommand{\halfRatioMinOAISearchBot}{1.7}
\newcommand{\halfRatioMaxOAISearchBot}{2.3}

\newcommand{\oneWOAISearchBot}{10.9}
\newcommand{\oneWGoogleOAISearchBot}{38.0}

\newcommand{\oneMonthOAISearchBot}{52.6}
\newcommand{\oneMonthGoogleOAISearchBot}{73.7}

\newcommand{\timeBytespider}{33}

\newcommand{\ratioBytespider}{2.8}
\newcommand{\ratioLoBytespider}{2.2}
\newcommand{\ratioHiBytespider}{3.2}

\newcommand{\slowerPctBytespider}{71}

\newcommand{\pSignTextBytespider}{$p < 0.001$}

\newcommand{\timeBingbot}{34}

\newcommand{\nonTwoxxAllBingbot}{16.8}

\newcommand{\oneWBingbot}{26.5}

\newcommand{\timeApplebot}{35}

\newcommand{\hazardPeakDayApplebot}{13}
\newcommand{\hazardPeakApplebot}{6.9}

\newcommand{\timeClaudeBot}{46}
\newcommand{\timeLoClaudeBot}{45}
\newcommand{\timeHiClaudeBot}{46}
\newcommand{\timeGoogleClaudeBot}{14}

\newcommand{\accClaudeBot}{473}

\newcommand{\ratioClaudeBot}{3.3}

\newcommand{\slowerPctClaudeBot}{88}

\newcommand{\accQfiftyClaudeBot}{3.8}

\newcommand{\sizeSmallClaudeBot}{45}

\newcommand{\sizeSmallRatioClaudeBot}{3.5}

\newcommand{\sizeLargeClaudeBot}{46}

\newcommand{\sizeLargeRatioClaudeBot}{2.3}

\newcommand{\typeEcommerceRatioClaudeBot}{6.4}

\newcommand{\typeNClaudeBot}{8}
\newcommand{\typeSlowerClaudeBot}{5}

\newcommand{\spoofBreakevenClaudeBot}{81}

\newcommand{\robReqTwoThousandRatioClaudeBot}{3.5}

\newcommand{\robReqFiveThousandRatioClaudeBot}{3.5}

\newcommand{\robPagesThreeHundredRatioClaudeBot}{3.3}

\newcommand{\robPagesThousandRatioClaudeBot}{3.3}

\newcommand{\robFirstMonthRatioClaudeBot}{3.5}

\newcommand{\robAccountHundredThousandRatioClaudeBot}{3.5}

\newcommand{\robNewPagesRatioClaudeBot}{2.2}

\newcommand{\robReqFiveHundredRatioClaudeBot}{3.5}

\newcommand{\robTwoXXRatioClaudeBot}{3.3}

\newcommand{\robQueryKeysRatioClaudeBot}{3.3}

\newcommand{\robRatioMinClaudeBot}{3.3}
\newcommand{\robRatioMaxClaudeBot}{3.5}

\newcommand{\funnelPairedShareClaudeBot}{96}

\newcommand{\halfNClaudeBot}{4}
\newcommand{\halfSlowerClaudeBot}{4}

\newcommand{\hazardPeakDayClaudeBot}{45}
\newcommand{\hazardPeakClaudeBot}{25.8}

\newcommand{\hazardAroundClaudeBot}{36.0}

\newcommand{\oneMonthClaudeBot}{20.8}

\newcommand{\threeMonthsClaudeBot}{82.0}

\newcommand{\timeGPTBot}{66}
\newcommand{\timeLoGPTBot}{61}
\newcommand{\timeHiGPTBot}{81}
\newcommand{\timeGoogleGPTBot}{14}

\newcommand{\accGPTBot}{547}

\newcommand{\ratioGPTBot}{4.7}

\newcommand{\slowerPctGPTBot}{91}

\newcommand{\pSignTextGPTBot}{$p < 0.001$}

\newcommand{\accQfiftyGPTBot}{7.7}

\newcommand{\sizeSmallGPTBot}{53}

\newcommand{\typeEcommerceGPTBot}{57}
\newcommand{\typeEcommerceGoogleGPTBot}{7}
\newcommand{\typeEcommerceRatioGPTBot}{8.1}

\newcommand{\typeNGPTBot}{9}
\newcommand{\typeSlowerGPTBot}{9}

\newcommand{\spoofBreakevenGPTBot}{90}

\newcommand{\robReqTwoThousandRatioGPTBot}{4.9}

\newcommand{\robReqFiveThousandRatioGPTBot}{4.3}

\newcommand{\robPagesThreeHundredRatioGPTBot}{4.8}

\newcommand{\robPagesThousandRatioGPTBot}{4.9}

\newcommand{\robFirstMonthRatioGPTBot}{4.0}

\newcommand{\robAccountHundredThousandRatioGPTBot}{4.7}

\newcommand{\robNewPagesRatioGPTBot}{$\infty$}

\newcommand{\robReqFiveHundredRatioGPTBot}{4.7}

\newcommand{\robTwoXXRatioGPTBot}{4.7}

\newcommand{\robQueryKeysRatioGPTBot}{5.0}

\newcommand{\robRatioMinGPTBot}{4.0}
\newcommand{\robRatioMaxGPTBot}{5.0}
\newcommand{\typeNineEcommerceRatioGPTBot}{8.3}

\newcommand{\funnelPairedShareGPTBot}{95}

\newcommand{\nonTwoxxAllGPTBot}{4.6}

\newcommand{\halfNGPTBot}{4}
\newcommand{\halfSlowerGPTBot}{4}

\newcommand{\hazardPeakDayGPTBot}{34}
\newcommand{\hazardPeakGPTBot}{5.2}

\newcommand{\oneMonthGPTBot}{9.0}

\newcommand{\threeMonthsGPTBot}{58.3}

\newcommand{\threeMonthsNotGPTBot}{41.7}

\newcommand{\timeGooglePerplexityBot}{12}

\newcommand{\ratioLoPerplexityBot}{4.9}

\newcommand{\decidedPerplexityBot}{376}
\newcommand{\slowerPctPerplexityBot}{73}

\newcommand{\pSignTextPerplexityBot}{$p < 0.001$}

\newcommand{\sizeSmallPerplexityBot}{7}
\newcommand{\sizeSmallGooglePerplexityBot}{9}

\newcommand{\spoofBreakevenPerplexityBot}{27}

\newcommand{\oneWPerplexityBot}{31.2}

\newcommand{\threeMonthsPerplexityBot}{49.5}

\newcommand{\altAboveGPTBot}{73.5}
\newcommand{\altBoundGPTBot}{65.5}
\newcommand{\unreachedGPTBot}{26}
\newcommand{\teaserMax}{76}

\newcommand{\edgeSpoofedClaudeBot}{54.1}
\newcommand{\edgeSpoofedMainClaudeBot}{25.2}

\newcommand{\edgeSpoofedGPTBot}{83.2}
\newcommand{\edgeSpoofedMainGPTBot}{60.3}
\newcommand{\edgeReqGooglebotDesktop}{107,428}
\newcommand{\edgeVerifiedGooglebotDesktop}{9.4}

\newcommand{\edgeVerifiedGooglebotSmartphone}{55.5}
\newcommand{\edgeSpoofedGooglebotSmartphone}{44.5}

\newcommand{\edgeSpoofedMainOAISearchBot}{38.3}

\newcommand{\edgeSpoofedMainPerplexityBot}{31.3}

\newcommand{\edgeRefetchedChatGPTUserSpoofed}{62}

\newcommand{\edgeRefetchedChatGPTUserVerified}{64}

\newcommand{\edgeRefetchedClaudeBotSpoofed}{64}

\newcommand{\edgeRefetchedClaudeBotVerified}{78}

\newcommand{\edgeRefetchedGPTBotSpoofed}{70}

\newcommand{\edgeRefetchedGPTBotVerified}{26}

\newcommand{\edgeRefetchedGooglebotSpoofed}{68}

\newcommand{\edgeRefetchedGooglebotVerified}{72}

\newcommand{\edgeRefetchedOAISearchBotSpoofed}{70}

\newcommand{\edgeRefetchedOAISearchBotVerified}{19}

\newcommand{\edgeRefetchedPerplexityBotSpoofed}{69}

\newcommand{\edgeRefetchedPerplexityBotVerified}{58}

\newcommand{\otherMonthsClaudeSearchBot}{0}

\newcommand{\otherMonthsClaudeUser}{1}

\newcommand{\otherMonthsPerplexityUser}{6}

\newcommand{\otherMonthsMetaWebIndexer}{9}

\newcommand{\timeOAISearchBotIfSpoofedMain}{17}

\newcommand{\timeClaudeBotIfSpoofedMain}{45}

\newcommand{\timeGPTBotIfSpoofedMain}{35}
\newcommand{\timeGoogleGPTBotIfSpoofedMain}{9}

\newcommand{\timePerplexityBotIfSpoofedMain}{10}
\newcommand{\timeGooglePerplexityBotIfSpoofedMain}{8}

\newcommand{\robotsRequests}{0}

\newcommand{\pagesMergedBingbot}{3.5}

\newcommand{\pagesMergedGooglebot}{1.1}

\newcommand{\pagesMergedGPTBot}{0.3}

\newcommand{\pagesMergedOAISearchBot}{0.8}

\newcommand{\qkeysMonth}{October 2026}
\newcommand{\typeNineCoverage}{48}

}{}

\newtcolorbox{summarybox}{enhanced,breakable,before upper={\widowpenalty=10000\clubpenalty=10000},sharp corners,boxrule=0pt,frame hidden,colback=machinebright,left=6pt,right=6pt,top=4pt,bottom=4pt,before skip=8pt,after skip=4pt}
\AtBeginDocument{\parfillskip=0pt plus 0.5\columnwidth}

\begin{document}
\title{Refetch times of AI crawlers: a paired comparison with Googlebot}
\subtitle{AI search crawlers take at least twice as long as Googlebot to fetch a page again, and OpenAI's and Anthropic's training crawlers three to five times as long}
\author{Jens E. d'Hondt, PhD}\authornote{Corresponding author.}\email{jens@prerender.io}\affiliation{\institution{Prerender.io}\country{}}
\author{Joe Walsh}\affiliation{\institution{Prerender.io}\country{}}

\begin{abstract}
\small AI answer engines learn about the web through three types of crawlers: training crawlers collect pages for future models, search crawlers keep the engine's index up-to-date, and user fetchers retrieve a page when a user's prompt triggers it.
When a publisher changes a page, an answer engine can show the change only after one of these crawlers fetches the page again.
Previous works have analyzed request counts and distinct pages, but none have measured how long a crawler takes to \emph{refetch} a page.
In this work, we measure the \emph{refetch time} of ten crawlers (including eight AI crawlers) on Prerender customer sites using a Kaplan-Meier survival analysis, and compare it with Googlebot on the same domains in the same months.
Googlebot fetched half of its pages again within \timeGoogleOAISearchBot{} days on a typical customer's site.
AI search crawlers are slower: OpenAI's took \timeOAISearchBot{} days and Perplexity's more than \curveDays.
Training crawlers differ by operator, from \timeMetaExternalAgent{} days for Meta's to \timeClaudeBot{} for Anthropic's and \timeGPTBot{} for OpenAI's.
User fetchers come back as often as users ask: OpenAI's took \timeChatGPTUser{} days.
A bootstrap and a sign test over customer accounts find these gaps significant, and they survive our robustness checks.
We conclude that a change to a page can take weeks longer to reach AI search indexes than to reach Google's, and one and a half to two months to reach OpenAI's and Anthropic's training crawlers, which matters to every publisher whose prices, stock or facts change.
\end{abstract}
\maketitle

\section{Introduction}

Prerender renders JavaScript pages for crawlers.
When a crawler requests a page from a customer's site, the customer's integration forwards the request to Prerender, which returns a rendered copy and logs which crawler asked for which page on which day.
These crawlers feed different systems: a search engine's index~\cite{brin98,manning08}, the corpus on which a language model is trained~\cite{longpre24}, or the index and live lookups behind an AI answer engine such as ChatGPT search or Perplexity, which retrieves pages to ground its answers~\cite{lewis20,zhang25}.
Each system holds a page in the form its crawler last fetched.
When a publisher changes a price, corrects an article or updates a product page, a system whose crawler has not fetched the page again still holds the old version.
As such, how long a crawler takes to fetch a page again decides how long a change can take to reach the system behind it.
Search engines have long scheduled their recrawls to keep their copies fresh~\cite{olston10}.
For AI answers, there is an indication that freshness matters too: one study found that the language models that rank retrieved pages tend to prefer content that looks recent~\cite{fang25}.

\begin{figure*}[t]
\centering
\begin{tikzpicture}[font=\small]
  \node[anchor=east,font=\small\bfseries] at (-0.15,0.65) {All sites};
  \teaserbar{0}{\timeOAISearchBot}{crawler}{OAI-SearchBot (AI search)}
  \teaserbar{-0.5}{\timeGoogleOAISearchBot}{googlebot}{Googlebot, same domains}
  \teaserbar{-1.2}{\timeGPTBot}{crawler}{GPTBot (AI training)}
  \teaserbar{-1.7}{\timeGoogleGPTBot}{googlebot}{Googlebot, same domains}
  \node[anchor=east,font=\small\bfseries] at (-0.15,-2.55) {E-commerce sites};
  \teaserbar{-3.2}{\typeEcommerceOAISearchBot}{crawler}{OAI-SearchBot (AI search)}
  \teaserbar{-3.7}{\typeEcommerceGoogleOAISearchBot}{googlebot}{Googlebot, same domains}
  \teaserbar{-4.4}{\typeEcommerceGPTBot}{crawler}{GPTBot (AI training)}
  \teaserbar{-4.9}{\typeEcommerceGoogleGPTBot}{googlebot}{Googlebot, same domains}
\end{tikzpicture}
\caption{\textbf{Googlebot fetches half of its pages again within about two weeks; OpenAI's search crawler takes about a month, and its training crawler about two months, and on e-commerce sites the gaps are larger still.}
Each bar is a crawler's median refetch time: the number of days by which it had fetched half of the pages it fetched in a month again, on a typical customer's site (Section~\ref{sec:summary}), \periodStart{} to \pooledLastMonth, on \accOAISearchBot{} accounts for OAI-SearchBot and \accGPTBot{} for GPTBot; Googlebot is the smartphone Googlebot user agent on the same domain-months. The lower block repeats the comparison on the domain-months of e-commerce sites (Section~\ref{sec:res-type}).}
\label{fig:teaser}
\end{figure*}
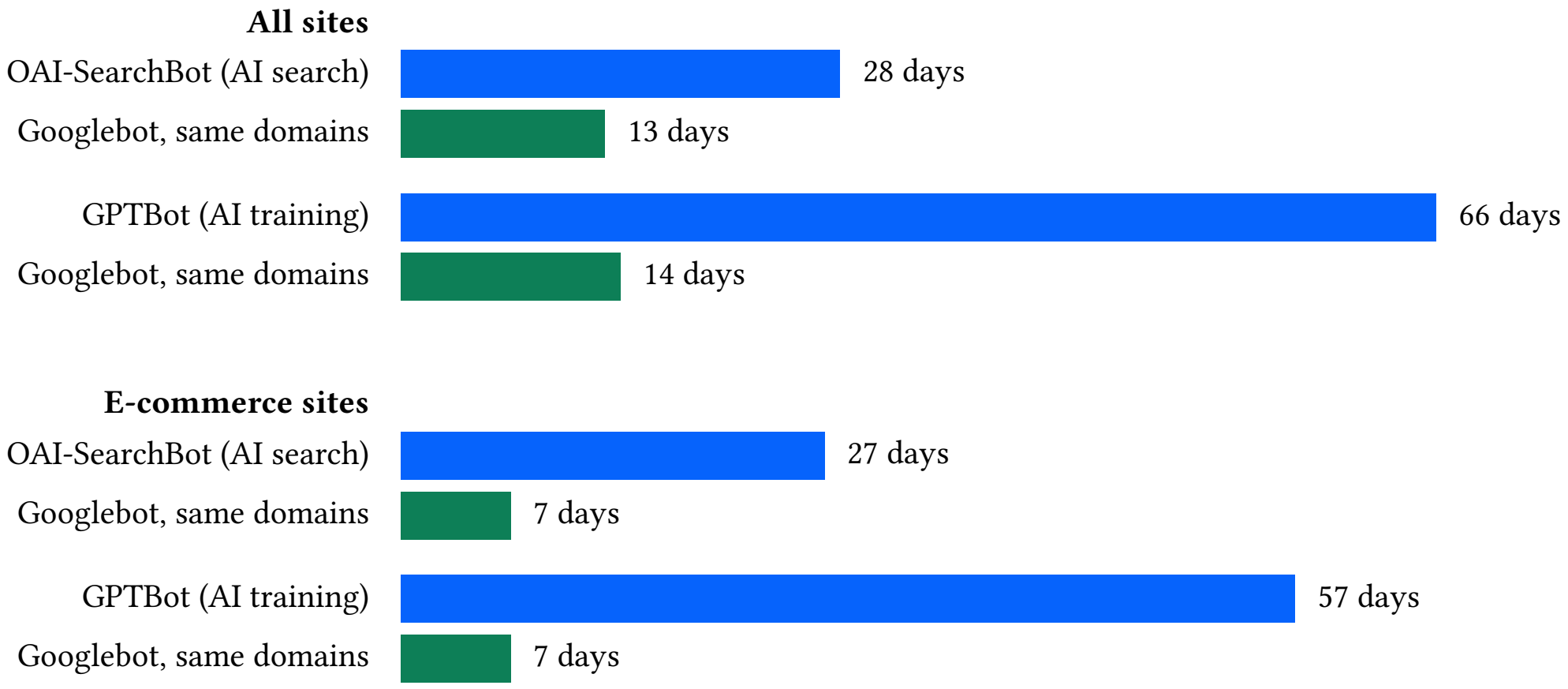

Published measurements of AI crawlers do not measure refetch times.
They fall short in at least one of the following ways: (a) they count requests or distinct pages~\cite{vercel24,cloudflare26uk}, not whether a crawler fetches a page it has already fetched, (b) they pool traffic over a vendor's whole network~\cite{cloudflare25yir,cloudflare25c}, which mixes how often a crawler refetches with how many sites it visits, or, (c) they report ``AI crawlers'' as one group~\cite{kinsta26}, although a training crawler, an AI search crawler and a fetcher that runs when a user asks have different reasons to come back to a page.
This leads us to the research question of this paper:
\begin{quote}
\emph{How long does each AI system's crawler take to fetch a page again, compared with Googlebot on the same sites?}
\end{quote}

In this work, we measure the \emph{refetch time} of ten crawlers (including eight AI crawlers): for each page a crawler fetched in a month, the number of days until it fetched the page again.
Our measurement differs from existing work in two ways.
First, it follows pages, not requests: a crawler that fetches a page twenty times on one day and never again has not refetched it, because all twenty fetches saw the same version of the page.
Second, it compares each crawler with Googlebot on the same domain in the same month, so that both crawlers meet a site of the same size, whose pages change equally often and which is equally popular, and it reports the crawlers by their type (training, AI search and AI user).
Figure~\ref{fig:teaser} previews the result for OpenAI's crawlers: over \nPooledMonths{} months, half of OAI-SearchBot's pages on a typical customer's site had been fetched again within \timeOAISearchBot{} days, and half of GPTBot's within \timeGPTBot{}, against \timeGoogleOAISearchBot{} and \timeGoogleGPTBot{} days for Googlebot on the same domains.
The gaps are largest on e-commerce sites, whose prices and stock are what a shopper asks an AI about (lower half of the figure): there, Googlebot refetched half of its pages within \typeEcommerceGoogleOAISearchBot{} days, OAI-SearchBot took \typeEcommerceRatioOAISearchBot{} times as long, and GPTBot \typeEcommerceRatioGPTBot{} times.

We start by discussing preliminaries and related work in Section~\ref{sec:prelim}.
Then, we present our contributions:
\begin{itemize}
  \item We define the refetch time of a page and measure it with the Kaplan-Meier estimator, pairing each crawler with Googlebot on the domains where both are busy (Section~\ref{sec:method}).
  \item We show that the AI search crawlers take at least twice as long as Googlebot (OAI-SearchBot \timeOAISearchBot{} days against \timeGoogleOAISearchBot{}, and PerplexityBot more than \curveDays{}), that the training crawlers split by operator (Meta-ExternalAgent and Amazonbot as fast as Googlebot, ClaudeBot and GPTBot \timeClaudeBot{} and \timeGPTBot{} days), that the user fetcher ChatGPT-User is slightly faster than Googlebot, and that ClaudeBot returns on a cycle of about \hazardPeakDayClaudeBot{} days (Sections~\ref{sec:res-search} to~\ref{sec:res-curve}).
  \item We test these gaps against alternative explanations: they hold on most accounts, on sites of every size and type, under ten variants of our settings and in every six-month cohort, and spoofed traffic would have to make up \spoofBreakevenOAISearchBot\% of OAI-SearchBot's pages to close its gap (Sections~\ref{sec:res-robust} to~\ref{sec:res-checks}).
\end{itemize}

\section{Preliminaries}\label{sec:prelim}

\subsection{Definitions and notation}

\paragraph{Crawler.}
A \emph{crawler} is a program that fetches web pages on behalf of a system, such as a language model's training corpus, a search engine's index, or an AI answer engine that answers a user's prompt.
Every request a crawler sends carries a \emph{user agent}, a string that names the crawler, for example GPTBot, and we name crawlers by it.
Anyone can send any user agent.
A request is \emph{spoofed} when it sends a crawler's user agent from an IP address outside the ranges the crawler's operator publishes.
The customer logs hold no client IP addresses to check this, so we never state that a request came from GPTBot, only that it identified as GPTBot: we write ``requests identifying as GPTBot''.
Section~\ref{sec:res-checks} measures how often requests are spoofed on the one site where we can check them.

\paragraph{Type.}
A crawler's \emph{type} is the way a page it fetches reaches a system, after what its operator documents (Table~\ref{tab:crawlers}).
An \emph{AI training} crawler collects pages for a language model's training corpus, which is collected in rounds, so a long refetch time is expected.
A \emph{search} or \emph{AI search} crawler collects pages for a search index, which is only useful while it matches the live page, so we expect it to refetch about as fast as Googlebot.
An \emph{AI user} fetcher retrieves a page when a user's prompt needs it, so it refetches a page as often as users ask about it.
Meta, Apple and Amazon document more than one use for their crawler, and ByteDance none for Bytespider; for these four, the type is the main use.

The difference between an AI search crawler and an AI user fetcher is subtle, since both serve the answers of the same engine.
OpenAI runs one of each: OAI-SearchBot crawls on OpenAI's own initiative to build the index behind ChatGPT's search, while ChatGPT-User fetches a page only when a user's prompt leads ChatGPT to it and, as OpenAI documents, is not used to crawl the web automatically~\cite{openai26bots}.
To illustrate, a user who asks ChatGPT which shops sell a certain pair of running shoes gets an answer from ChatGPT's index, built by OAI-SearchBot, without any request to the shop.
A user who pastes the link to the shop's product page and asks what the shoes cost makes ChatGPT fetch that page live, and the request reaches the shop as ChatGPT-User.
OpenAI documents these two roles, but not how ChatGPT decides between its index and a live fetch for a given prompt~\cite{openai26bots}.

Anthropic, Meta and Perplexity have launched an AI search crawler or a user fetcher more recently: Claude-SearchBot and Claude-User~\cite{anthropic26bots}, Meta-WebIndexer~\cite{meta26bots} and Perplexity-User~\cite{perplexity26bots}.
We leave these four out, because too few accounts have enough data for them yet: the aggregation of Section~\ref{sec:summary} needs 20 accounts with a domain on which both the crawler and Googlebot are busy, and the four meet this in only \otherMonthsClaudeSearchBot, \otherMonthsClaudeUser, \otherMonthsMetaWebIndexer{} and \otherMonthsPerplexityUser{} of the \nPooledMonths{} months.
The same queries can measure them once they have a longer history.

\begin{table*}[t]
\centering\small
\caption{The ten crawlers, by type, with what each operator documents its crawler is for.}
\label{tab:crawlers}
\begin{tabularx}{\linewidth}{@{}lllX@{}}
\toprule
Crawler & Operator & Type & What the operator documents \\
\midrule
OAI-SearchBot & OpenAI & AI search & Surfacing websites in ChatGPT's search; a site that blocks it is not shown in ChatGPT search answers~\cite{openai26bots} \\
PerplexityBot & Perplexity & AI search & Surfacing and linking websites in Perplexity's results; not used for training~\cite{perplexity26bots} \\
ChatGPT-User & OpenAI & AI user & Fetching pages for a user's request, not crawling automatically~\cite{openai26bots} \\
GPTBot & OpenAI & AI training & Crawling content that may train OpenAI's foundation models; blocking it does not affect search~\cite{openai26bots} \\
ClaudeBot & Anthropic & AI training & Collecting content that could contribute to model training~\cite{anthropic26bots} \\
Meta-ExternalAgent & Meta & AI training & Training AI models, or improving products by indexing content~\cite{meta26bots} \\
Amazonbot & Amazon & AI training & Improving Amazon's products and services; may train Amazon's models~\cite{amazon26bots} \\
Bytespider & ByteDance & AI training & No purpose published by ByteDance \\
Bingbot & Microsoft & Search & Microsoft's search crawler \\
Applebot & Apple & Search & Search in Spotlight, Siri and Safari; may also train Apple's models~\cite{apple26bots} \\
\bottomrule
\end{tabularx}
\end{table*}

\begin{table*}[t]
\centering\small
\caption{Published measurements of AI crawlers, against this study. ``Refetch'' asks whether a study measures if a crawler fetches a page it has already fetched; ``Paired'' whether it compares crawlers on the same site.}
\label{tab:related}
\setlength{\tabcolsep}{2pt}\small
\begin{tabular*}{\textwidth}{@{}llll@{\extracolsep{\fill}}cc@{}}
\toprule
Study & Population & Window & Measures & Refetch & Paired \\
\midrule
Cloudflare~\cite{cloudflare25yir} & Cloudflare's network & 2025 & Share of requests & no & no \\
Cloudflare~\cite{cloudflare26uk} & Cloudflare's network & 2 months to Jan.\ 2026 & Unique URLs & no & no \\
Vercel and MERJ~\cite{vercel24} & Vercel's network & 2024 & Volume, JavaScript & no & no \\
Botify~\cite{botify26} & 7B+ enterprise log lines & 2025 to 2026 & OpenAI against Google & no & no \\
Kinsta~\cite{kinsta26} & 5{,}000+ WordPress sites & Not stated & Spread over sites & no & no \\
Peer~\cite{peer26} & 924 WordPress sites & Sep.\ to Oct.\ 2026 & Concentration over sites & no & no \\
\midrule
This study (ours) & \nActiveAll{} accounts, \nPagesCrawlers{}B pages & Nov.\ 2024 to Oct.\ 2026 & Refetch time & yes & yes \\
\bottomrule
\end{tabular*}
\end{table*}

\paragraph{Googlebot.}
Throughout, \emph{Googlebot} means the smartphone Googlebot user agent (the Googlebot string that contains ``Android'').
We use it for two reasons.
First, Google has crawled with the smartphone agent since July 2024~\cite{google24mobile}, so it is the Googlebot that indexes the pages.
Second, most requests sending the desktop Googlebot string are not from Google: only \edgeVerifiedGooglebotDesktop\% of the \edgeReqGooglebotDesktop{} such requests pass verification on the one site where we can check, against \edgeVerifiedGooglebotSmartphone\% for the smartphone string (Section~\ref{sec:res-checks}).
Googlebot shares its purpose with the search and AI search crawlers, so for them it is a fair baseline; for the training crawlers it is a reference point, not a standard they should meet.

\paragraph{Page.}
A \emph{page} is a URL path on a domain without its query string, so \texttt{/shoes?color=red} and \texttt{/shoes} are the same page.\footnote{This merges few pages: in \qkeysMonth, \pagesMergedOAISearchBot\% of OAI-SearchBot's pages and \pagesMergedGPTBot\% of GPTBot's were fetched with two or more sets of query parameter names (such as \texttt{?color=} and \texttt{?size=}), against \pagesMergedGooglebot\% of Googlebot's and, the most of any crawler, \pagesMergedBingbot\% of Bingbot's. Counting a page as its path plus its query parameter names changes no median by more than \robQueryKeysShift{} days (Section~\ref{sec:res-variants}).}

\paragraph{Account and domain.}
An \emph{account} is one Prerender customer account, and it can hold several domains.
An account is \emph{active} in a month when it made at least 30{,}000 crawler requests in that month, about 1{,}000 a day.
A \emph{domain-month} is one domain in one month, the unit on which we measure.

\paragraph{Fetch days.}
For each month, crawler and page, our data hold the set of days of the month on which the crawler fetched the page.
Since the days are kept per page, the times in this paper are exact to the day; days are calendar days in UTC.
A \emph{fetch} is any request the crawler sent for the page, whatever the response, since a redirect or an error also tells the crawler what the page holds now.

\paragraph{Refetch time.}
For a page a crawler fetched in a month, its \emph{initial fetch} is the first day the crawler fetched it in that month, and its \emph{refetch time} is the number of days from the initial fetch to the next day on which the crawler fetched the page, in the same month or any later one.
The literature calls this the \emph{revisit interval}~\cite{cho03refresh}.
A page that the crawler has not fetched again by \followedTo, the last day of our data, has no known refetch time: we only know that it is longer than the number of days we \emph{followed} the page (i.e., the days from its initial fetch to \followedTo).
Such a page is \emph{censored}, the term survival analysis uses for an observation that ends before the event it waits for~\cite{kaplan58,klein03}.

\paragraph{Kaplan-Meier estimator.}
Survival analysis studies how long subjects wait for an event, such as a patient's relapse or a machine's failure, when some subjects leave the observation before the event happens.
The Kaplan-Meier estimator~\cite{kaplan58} estimates, for every waiting time $k$, the share of subjects still waiting after $k$, without dropping or guessing for the subjects that left.
Intuitively, it multiplies, over the times up to $k$, the share of the subjects still observed at each time that did not have the event then; a subject that leaves counts for as long as it was observed.
Klein and Moeschberger~\cite{klein03} describe the estimator and its assumptions in detail.

\subsection{Problem definition}

\noindent\textbf{Problem 1 (Refetch curve and median refetch time).}
Given a crawler $c$, a domain $d$ and a month $t$, let $P_{c,d,t}$ be the set of pages $c$ fetched on $d$ in $t$, each with its refetch time or its censoring time.
Estimate the \emph{refetch curve}, the share of pages refetched within $k$ days of their initial fetch,
\[
R_{c,d,t}(k) = 1 - \prod_{j \le k} \Bigl(1 - \frac{e_j}{n_j}\Bigr),
\]
where $e_j$ is the number of pages of $P_{c,d,t}$ refetched after exactly $j$ days and $n_j$ the number still waiting and still followed on day $j$ (the Kaplan-Meier estimator, with pages as subjects).
Combine the curves of all domain-months into one curve $R_c(k)$ for a typical customer (Section~\ref{sec:summary}), and find the \emph{median refetch time}
\[
T_c = \min \{ k : R_c(k) \ge 1/2 \}.
\]
Compare both with Googlebot's on the same domain-months.
\emph{Intuitively, $R_c(k)$ is the share of its pages the crawler had fetched again within $k$ days on a typical customer's site, and $T_c$ the day by which it had fetched half of them again.}

A simpler definition would average the days until a refetch over all pages.
We do not use it, for two reasons.
First, many pages have no refetch time yet, so we estimate the curve, which uses every page for as long as we followed it (Section~\ref{sec:summary}), and read the median off it rather than a mean, because the median exists as soon as half of the pages have been refetched, while a mean needs the refetch time of every page.
Second, we work per domain and month, because a crawler's refetch time depends on the site as much as on the crawler: a site whose pages rarely change gives no crawler a reason to refetch.
Comparing a crawler with Googlebot only on the same domain in the same month removes the effect of which sites a crawler visits.

The inputs are only the days on which each crawler fetched each page.
No page content, no client IP address and no information about whether a page changed enter the measurement.
As such, a refetch time says how soon a crawler fetched a page again, not whether the system behind it took up a change, nor why the crawler came back.

\subsection{Related work}

\paragraph{Revisit policy and change.}
How often a crawler should come back to a page is an old question for search engines.
Brewington and Cybenko~\cite{brewington00} and Fetterly et al.~\cite{fetterly03} measured how often web pages change.
Cho and Garcia-Molina estimated a page's change rate from repeated visits~\cite{cho03estimating} and derived refresh policies that keep a crawler's copies fresh~\cite{cho03refresh}, Cho and Ntoulas detected change by sampling a site's pages~\cite{cho02}, and later work scheduled revisits by the crawler's resources~\cite{coffman98,edwards01} or by how long a page's content stays relevant~\cite{olston08}.
These works design a crawler's revisits from the crawler's side, with the change rate known or estimated from its own visits.
We measure from the publisher's side when deployed crawlers actually come back, without knowing when the pages change.

\paragraph{Volume and share of traffic.}
Cloudflare reports each crawler's share of requests across its network~\cite{cloudflare25yir}, Vercel and MERJ measured the volume of each AI crawler and whether it runs JavaScript~\cite{vercel24}, and Botify measured the growth of OpenAI's crawling against Google's in enterprise logs~\cite{botify26}.
These studies count requests over a whole network.
A crawler that fetches the same 1{,}000 pages every day and a crawler that fetches 1{,}000 new pages every day send the same number of requests, so a request count cannot tell whether a crawler keeps its copies current or only discovers new pages.
Pooled over a network, a count also grows with the number of sites a crawler visits, so it cannot say how often any one site is visited again.

\paragraph{Breadth.}
Cloudflare reports that Googlebot reaches about 1.70 times as many unique URLs as ClaudeBot and 1.76 times as many as GPTBot~\cite{cloudflare26uk}.
A unique URL counts once however often it is fetched, so this shows how much of the web a crawler has seen, not how current its copy of each page is.

\paragraph{Spread over sites.}
Two studies of WordPress sites report how unevenly AI crawler traffic is spread over sites~\cite{kinsta26,peer26}.
They measure volume per site rather than refetches, and they do not pair crawlers on the same site.

Table~\ref{tab:related} sets the crawler studies side by side.
To the best of our knowledge, none of them measures whether or when a crawler refetches a page it has already fetched.
Yet this is the question a publisher faces after changing a page: not how much a crawler fetches, nor how many pages it has seen, but how soon it sees the change.
Answering it needs a measurement that follows each page over time, and that compares crawlers on the same sites; this paper provides both.
Since there is no published figure to compare against, our baseline is Googlebot itself, measured on the same domains.

\section{Methodology: measuring refetch times across domains and crawlers}\label{sec:method}

Section~\ref{sec:prelim} named the two challenges behind Problem~1: a crawler's refetch time depends on where it crawls, and many pages are not refetched before the data ends.
Our measurement addresses them in three steps: (a) it pairs each crawler with Googlebot on the same domain in the same month, (b) it follows each page from its initial fetch across all later months, and, (c) it estimates the refetch curve with the Kaplan-Meier estimator per domain-month, combines the curves into a typical curve per crawler over accounts and months, and reads the median refetch time off it, with intervals from a bootstrap over accounts.
On these steps rests the headline: half of OAI-SearchBot's pages had been fetched again within \timeOAISearchBot{} days and half of GPTBot's within \timeGPTBot{}, against \timeGoogleOAISearchBot{} and \timeGoogleGPTBot{} for Googlebot.
We now present the pairing (Section~\ref{sec:pairing}), followed by the following of pages (Section~\ref{sec:counting}), and finally the aggregation, the daily hazard and the splits by site (Section~\ref{sec:summary}).
Table~\ref{tab:config} lists every setting with its reason; unless mentioned otherwise, all results use it.

\begin{table*}[t]
\centering\small
\caption{Default configuration. Unless mentioned otherwise, every result in Section~\ref{sec:results} uses these settings.}
\label{tab:config}
\begin{tabularx}{\linewidth}{@{}lXX@{}}
\toprule
Setting & Value & Reason \\
\midrule
Period & \periodStart{} to \periodEnd, \nMonths{} whole months & Every month for which our data hold fetch days per page \\
Follow-up & To \followedTo & The end of the data; November 2026 is held out for a confirmation \\
Typical curve & Pages first fetched \periodStart{} to \pooledLastMonth{} (\nPooledMonths{} months), days 1 to \curveDays{} after the initial fetch & Every page of these months was followed \curveDays{} days, so the same domain-months enter every day of the curve \\
Active account & 30{,}000+ crawler requests in the month & Leaves out small and dormant accounts, whose numbers swing from month to month \\
Pairing, volume & Crawler and Googlebot each 1{,}000+ requests on the domain in the month & Both crawlers active throughout the month \\
Pairing, pages & Crawler 100+ distinct pages in the month & One page more or less moves the refetch curve by at most one point \\
Smallest cell & 20 accounts with a paired domain & No number rests on a few customers \\
Interval & 95\%, bootstrap over accounts, 1{,}000 resamples, fixed seed & Accounts are the independent unit \\
Tests & Paired bootstrap of the ratio to Googlebot, and a sign test over accounts, both Holm-corrected & Accounts are the independent unit; the log-rank test would treat pages as independent \\
\bottomrule
\end{tabularx}
\end{table*}

\subsection{Pairing each crawler with Googlebot}\label{sec:pairing}

Without pairing, a crawler that visits mostly large, rarely changing sites would look like a crawler that rarely refetches.
We remove this by comparing two crawlers only on domains where both crawl, in the same month.
Formally, a domain-month $(d,t)$ is \emph{paired} for crawler $c$ when (a) the account is active in $t$, (b) both $c$ and Googlebot made at least 1{,}000 requests to $d$ in $t$, and (c) $c$ fetched at least 100 distinct pages on $d$ in $t$.
The third rule keeps the estimate from resting on a handful of pages: with 10 pages, one refetch more or less would move the refetch curve by ten points, and with 100 pages by at most one.
The rules leave out only small accounts and quiet domains: in the months we aggregate (Section~\ref{sec:summary}), the paired domain-months still hold \funnelPairedShareOAISearchBot\% of OAI-SearchBot's requests, \funnelPairedShareGPTBot\% of GPTBot's and \funnelPairedShareClaudeBot\% of ClaudeBot's.

\subsection{Following each page across months}\label{sec:counting}

For each crawler, domain-month and page, we merge the page's fetch days over all its rows (one per user agent string and set of query parameter names), so that a page is counted once.
We look for the next fetch day in the rest of the month and then in every later month up to \periodEnd.
Each page is then a subject of the Kaplan-Meier estimator (Section~\ref{sec:prelim}): the refetch is its event, and a page not refetched by \followedTo{} leaves the observation on that day.
To illustrate, a page fetched on 3 and 20 March 2026 has a refetch time of 17 days, and a page fetched on 6 March and never again up to \followedTo{} is censored after 239 days: it counts as still waiting on each of those 239 days, and then leaves the estimate, neither dropped nor counted as refetched.
Since only days are kept, several fetches on the same day count as one, so retries and redirects within a day do not make a crawler look as if it refetched.

A page fetched in several months enters each of those months once, each time with the first fetch of that month as its initial fetch.
As such, a page a crawler fetches rarely enters fewer months than one it fetches daily, and the median refetch time describes the pages a crawler was fetching in a month, the set a publisher's change would meet, not every page it has ever seen.

\subsection{Aggregation over accounts and months, and splits by site}\label{sec:summary}

For each crawler and each day $k$ from 1 to \curveDays{}, we take the median of $R_{c,d,t}(k)$ over each account's paired domain-months, and then the median over accounts, so that a customer with many domains or many months counts once.
This gives the \emph{typical curve} $R_c(k)$, the refetch curve of a typical customer, from which $T_c$ is read as in Problem~1; Googlebot's typical curve is built the same way on the same domain-months.

The typical curve must rest on the same domain-months on every day $k$, or it moves for reasons that have nothing to do with the crawler.
A page first fetched in October 2026 was followed for at most 30 days, so if October's domain-months entered the curve, they would leave it on day 31, and the curve would jump on that day because a set of sites stopped counting, not because the crawler came back.
The same would happen on day 61 for September, and so on.
We therefore pool only the domain-months from \periodStart{} to \pooledLastMonth{} (\nPooledMonths{} of the \nMonths{} months), every page of which was followed for at least \curveDays{} days, and read the curve on days 1 to \curveDays.
Pages first fetched in the later months are left out, but their fetch days still count as refetches of earlier pages.

\paragraph{Why not a median per domain-month.}
A simpler aggregation would take the median refetch time of each domain-month and then the median of those.
For the slow crawlers, this would rest on a guess, because a domain-month in which fewer than half of the pages were refetched within \curveDays{} days has no median, only a lower bound.
For GPTBot, this holds for \unreachedGPTBot\% of the domain-months.
Ranking them as slower than every measured median gives \altAboveGPTBot{} days, and counting them at their lower bound gives \altBoundGPTBot.
Combining the curves instead needs no guess, since a domain-month whose curve stays below one half still counts, with its own value, on every day.

The 95\% confidence intervals come from a bootstrap over accounts (1{,}000 resamples with a fixed seed), recomputing the typical curve and its crossing of one half on each resample, since accounts, not requests or domains, are the independent unit; throughout the paper, a bracket or an ``interval'' means this interval.
A crawler or a day of a curve is reported only when at least 20 accounts have a paired domain-month in it.

\paragraph{Refetch schedule.}
To see on which days after a fetch a crawler comes back to its pages, its \emph{refetch schedule}, we read the \emph{daily hazard} off the typical curve: for each day $k$, the share of the pages not yet refetched that the crawler refetched on day $k$.
A crawler that revisits each site on a fixed cycle shows a peak in its hazard at the length of that cycle.
Since the typical curve rests on the same domain-months on every day, such a peak is the crawler's doing, not a change in which sites are counted.
A hazard that is highest on the first day and falls from there shows no cycle, and says little about how soon most pages are refetched: the pages a crawler refetches often leave the waiting pages first, so the pages still waiting are more and more those it rarely comes back to, and the hazard falls even when the crawler keeps the same pace.

\paragraph{Splits by site.}
To see whether a gap holds on different kinds of site, we split the paired domain-months by two properties of the site, and repeat the aggregation on each part: (a) its \emph{size}, measured as the number of pages Googlebot fetched on the domain in the month, in three bands cut near the terciles (\sizePagesQone{} and \sizePagesQtwo{} pages) at round numbers: under 2{,}000, 2{,}000 to 10{,}000, and over 10{,}000 pages, and, (b) its \emph{type} (e-commerce, media, SaaS and others), which an automated classifier read from each domain's homepage.
We keep the labels the classifier gave with a confidence of at least 7 out of 10, which cover \typeCoverage\% of the paired domain-months.
The classifier is a language model: one call over the rendered homepage's text, title and meta description returns one of fourteen site types with a confidence from 0 to 10.
Against hand labels, it predicts the right site type for about 85 to 90\% of domains, as its developers report.
A cell of either split is reported only when at least 20 accounts have a paired domain-month in it.

\section{Results}\label{sec:results}

\begin{figure*}[t]
\centering
\includegraphics[width=0.85\textwidth]{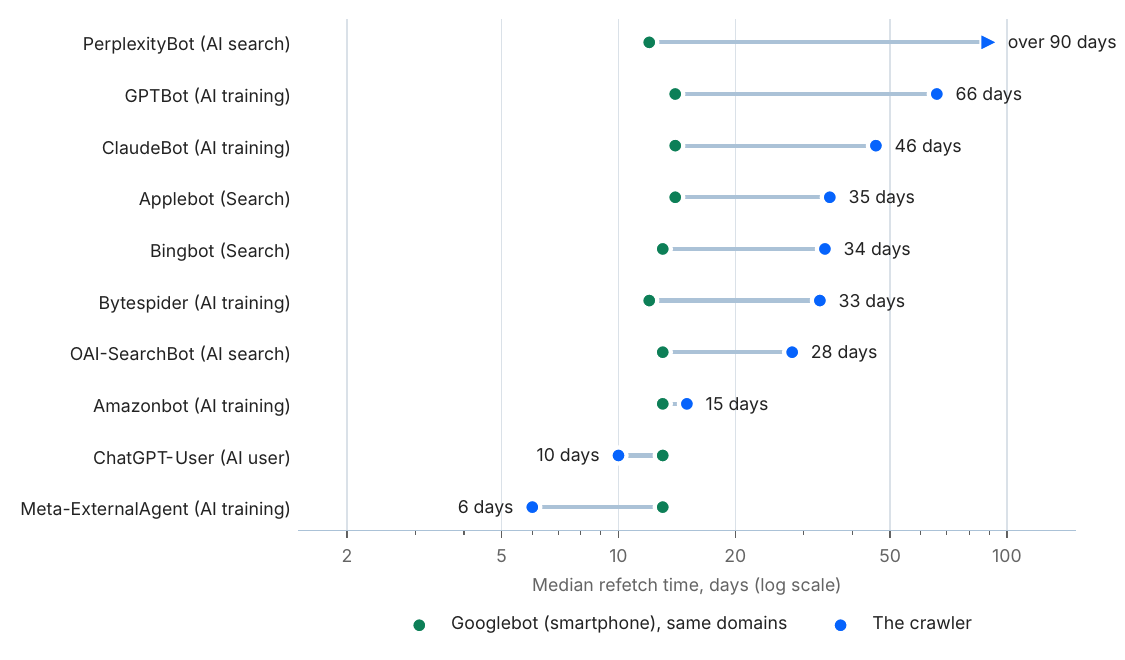}
\caption{\textbf{The AI search crawlers take at least twice as long as Googlebot to refetch a page; among the training crawlers, GPTBot and ClaudeBot take far longer than the others.}
Median refetch time for each crawler (blue) and for smartphone Googlebot on the same domain-months (green), with the crawler's type; a triangle marks a median beyond \curveDays{} days; log scale.
The first day on which the typical curve of a customer reaches one half, \periodStart{} to \pooledLastMonth, followed to \followedTo. Crawlers as named by their user agent.}
\label{fig:times}
\end{figure*}

\begin{table*}[t]
\centering\small
\caption{Median refetch time and the share refetched within 30 days, per crawler, against Googlebot on the same domain-months, \periodStart{} to \pooledLastMonth, with the two significance tests of Section~\ref{sec:results}. Times in days; brackets are 95\% bootstrap intervals over accounts; $>$\curveDays: the curve does not reach one half within \curveDays{} days. Ratio: the crawler's median over Googlebot's. Slower on: the accounts on which the crawler's own median is longer than Googlebot's, of those where the two differ. p, sign: the sign test over those accounts; p, boot: the paired bootstrap of the ratio, whose smallest possible value is 0.02 (1{,}000 resamples, then the correction); both Holm-corrected over the ten crawlers. G: Googlebot. Upper block: search crawlers and user fetchers; lower block: training crawlers. Crawlers as named by their user agent.}
\label{tab:times}
\setlength{\tabcolsep}{3pt}\footnotesize
\begin{tabular*}{\textwidth}{@{}l@{\extracolsep{\fill}}rrrrrrrrr@{}}
\toprule
 & & \multicolumn{3}{c}{Median refetch time (days)} & & \multicolumn{2}{c}{p} & \multicolumn{2}{c}{Within 30 days (\%)} \\
\cmidrule(lr){3-5}\cmidrule(lr){7-8}\cmidrule(l){9-10}
Crawler & Accounts & Crawler & G & Ratio & Slower on & sign & boot & Crawler & G \\
\midrule
\timerow{OAI-SearchBot}{OAISearchBot}
\timerow{PerplexityBot}{PerplexityBot}
\timerow{ChatGPT-User}{ChatGPTUser}
\timerow{Bingbot}{Bingbot}
\timerow{Applebot}{Applebot}
\midrule
\timerow{GPTBot}{GPTBot}
\timerow{ClaudeBot}{ClaudeBot}
\timerow{Bytespider}{Bytespider}
\timerow{Amazonbot}{Amazonbot}
\timerow{Meta-ExternalAgent}{MetaExternalAgent}
\bottomrule
\end{tabular*}
\end{table*}

\begin{figure*}[t]
\centering
\includegraphics[width=\textwidth]{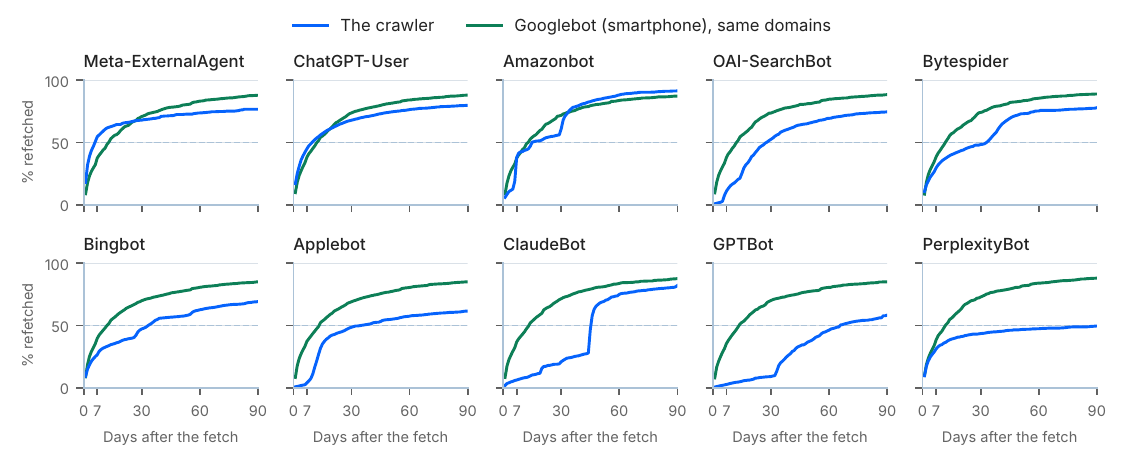}
\caption{\textbf{Googlebot refetches most of its pages within weeks; the AI search crawlers follow more slowly, and GPTBot and ClaudeBot come back to most of their pages only after one to three months.}
Each panel is one crawler: the share of its pages it had fetched again within $k$ days of the initial fetch, for $k$ from 1 to \curveDays{} (blue), and Googlebot's on the same domain-months (green); the dashed line marks half, where the curve crosses the median refetch time. Typical curves (Section~\ref{sec:summary}). Panels ordered as in Figure~\ref{fig:times}; crawlers as named by their user agent.}
\label{fig:curve}
\end{figure*}

The purpose of our experiments was fourfold: (a) to measure how long AI crawlers take to refetch a page against Googlebot, (b) to test whether the differences hold across customers, site sizes and site types, (c) to read each crawler's refetch schedule, and, (d) to bound how far spoofed traffic and our own choices could move the measured times.
We do not assess whether a system took up a change or why a crawler refetches (Section~\ref{sec:prelim}).

\paragraph{Data.}
We use two sources:
\begin{itemize}
  \item \textbf{Customer request logs.} Our data hold, for every customer site, month, crawler user agent and page, the days on which the page was fetched, from November 2024 on. Over the paired domain-months, we followed \nPagesCrawlers{} billion pages of the ten crawlers and \nPagesGoogle{} billion of Googlebot, counting a page once for each crawler and month in which it was fetched. These are Prerender's customers, mostly sites built on JavaScript frameworks, and a crawler appears only when the customer's integration forwards its requests to Prerender. The result therefore describes how crawlers behave on these sites, not on the web as a whole.
  \item \textbf{prerender.io edge logs.} The edge logs of Prerender's own website hold the client IP address of every request, which we check against the address lists and reverse DNS names each crawler operator publishes. We use the logs from 8 October to \edgeEnd{} only to measure how often a crawler is spoofed (i.e., its user agent is adopted, but the IP address is not in the operator's published ranges), and whether spoofers refetch pages (Section~\ref{sec:res-checks}).
\end{itemize}

\paragraph{Baselines.}
Smartphone Googlebot on the same domains is the baseline (Section~\ref{sec:prelim}).
Bingbot, the other search engine's crawler, is reported alongside, as a second index crawler.

\paragraph{Metrics.}
The headline metric is the median refetch time (Problem~1), in days: the day by which a crawler had fetched half of its pages again, which needs no window.
Next to it, the refetch curve gives the share of pages refetched within a given number of days, for example within 30 days, and the ratio of a crawler's median to Googlebot's gives the size of a gap.

\paragraph{Significance tests.}
We test whether a crawler's median refetch time differs from Googlebot's in two ways, both with accounts as the independent unit.
First, we compute the \emph{ratio} of the two medians on each bootstrap resample, drawing the crawler's and Googlebot's curves from the same resampled accounts so that the pairing holds; its 95\% interval excludes 1 when the gap is significant, and the share of resamples on the other side of 1 gives a two-sided p-value.
Second, a \emph{sign test} reads each account's own median refetch time off the median curve of its paired domain-months, for the crawler and for Googlebot, and counts the accounts on which the crawler is slower; an exact binomial test asks whether that count differs from one half.
An account whose two medians are equal, or on which neither curve reaches one half, is left out of the count.
Both tests are corrected for testing ten crawlers with Holm's method~\cite{holm79}.
We do not use the log-rank test, the textbook test for comparing two Kaplan-Meier curves~\cite{klein03}, because it treats every page as independent: pages of one site share its crawl schedule, so with billions of pages the test would call any gap significant.

\paragraph{Implementation.}
The analysis is written in Python (NumPy, Polars) on the per-page fetch days, the same code for every crawler.
The data are Prerender customer data and cannot be shared, so the study cannot be reproduced outside Prerender; inside Prerender, every number in this paper is recomputed from saved queries and a frozen copy of their results.

\subsection{Refetch times of the AI search crawlers}\label{sec:res-search}

\begin{figure*}[t]
\centering
\includegraphics[width=0.85\textwidth]{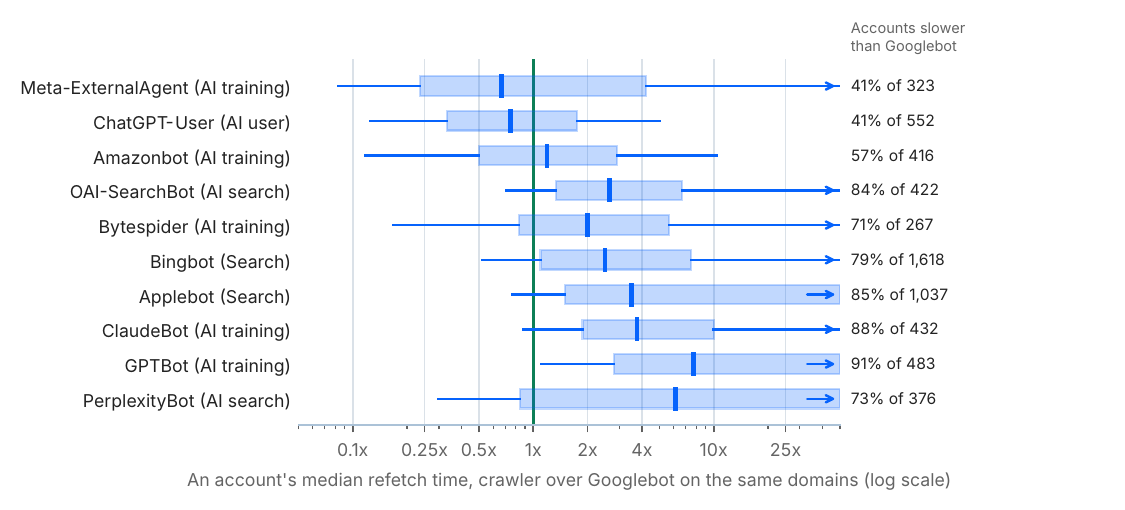}
\caption{\textbf{Most customers see the same gap as the pooled medians: OAI-SearchBot, Applebot, ClaudeBot and GPTBot are slower than Googlebot on four out of five accounts or more.}
For each account, its own median refetch time for the crawler divided by Googlebot's on the same domain-months; the box spans the middle half of the accounts (25th to 75th percentile), the whiskers the 10th to 90th percentile, and the bar is the median account; an arrow marks a percentile at which the crawler had not refetched half of the account's pages. The green line marks parity. Right: the share of accounts on which the crawler is the slower one (the sign test of Table~\ref{tab:times}). Log scale; crawlers ordered as in Figure~\ref{fig:times}, as named by their user agent.}
\label{fig:accounts}
\end{figure*}

\begin{figure*}[t]
\centering
\includegraphics[width=\textwidth]{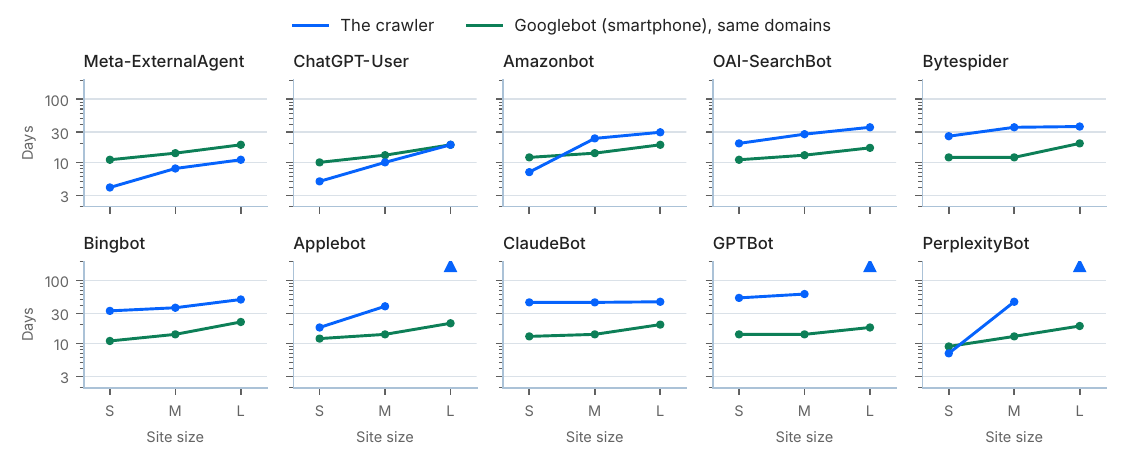}
\caption{\textbf{On larger sites, almost every crawler takes longer, and the AI search crawlers and GPTBot fall further behind Googlebot, while ClaudeBot takes about as long on every size.}
Each panel is one crawler: its median refetch time on the domain-months of each size band (blue), and Googlebot's on the same domain-months (green). S: Googlebot fetched under 2{,}000 pages of the domain in the month; M: 2{,}000 to 10{,}000; L: over 10{,}000. A triangle at the top marks a band whose curve does not reach one half within \curveDays{} days. Log scale; bands with 20 or more accounts; crawlers as named by their user agent.}
\label{fig:size}
\end{figure*}

Figure~\ref{fig:times} plots each crawler's median refetch time, and Table~\ref{tab:times} gives the numbers.
We see that requests identifying as OAI-SearchBot had refetched half of their pages after \timeOAISearchBot{} days (95\% interval \timeLoOAISearchBot{} to \timeHiOAISearchBot{}, \accOAISearchBot{} accounts), against \timeGoogleOAISearchBot{} for Googlebot on the same domains.
Requests identifying as PerplexityBot had not refetched half of their pages within \curveDays{} days, against \timeGooglePerplexityBot{} days for Googlebot: their curve rises fast in the first week and then flattens just below one half (Section~\ref{sec:res-curve}), so its median lies somewhere beyond the days we read.
Both gaps are significant.
OAI-SearchBot's median is \ratioOAISearchBot{} times Googlebot's (95\% interval \ratioLoOAISearchBot{} to \ratioHiOAISearchBot), and on \slowerOAISearchBot{} of the \decidedOAISearchBot{} accounts where the two differ (\slowerPctOAISearchBot\%), OAI-SearchBot was the slower one (sign test, \pSignTextOAISearchBot).
PerplexityBot's median is at least \ratioLoPerplexityBot{} times Googlebot's (the lower end of the 95\% interval, since in most resamples its curve does not reach one half within \curveDays{} days), and it was the slower one on \slowerPctPerplexityBot\% of \decidedPerplexityBot{} accounts (\pSignTextPerplexityBot).
This is not what their purpose leads one to expect (Section~\ref{sec:prelim}).
OAI-SearchBot's time is instead close to those of the other two search crawlers, Bingbot (\timeBingbot{} days) and Applebot (\timeApplebot{}), so it is Googlebot that refetches unusually fast, and OAI-SearchBot refetches like the smaller search engines; PerplexityBot is slower still.
Therefore, a change to a page can take weeks longer to reach the AI search indexes than to reach Google's.
Our logs cannot tell whether the AI search crawlers refetch more slowly because they crawl on a smaller budget or because they pick the pages they expect to change.

\begin{summarybox}\textbf{Summary.} The AI search crawlers are slower than Googlebot by weeks. OAI-SearchBot needed \timeOAISearchBot{} days to refetch half of its pages, where Googlebot needed \timeGoogleOAISearchBot{}, and PerplexityBot took longer still. A change to a page can therefore take weeks longer to reach ChatGPT search and Perplexity than to reach Google.
\end{summarybox}

\subsection{Refetch times of the training crawlers and the user fetcher}\label{sec:res-other}

\begin{figure*}[t]
\centering
\includegraphics[width=0.85\textwidth]{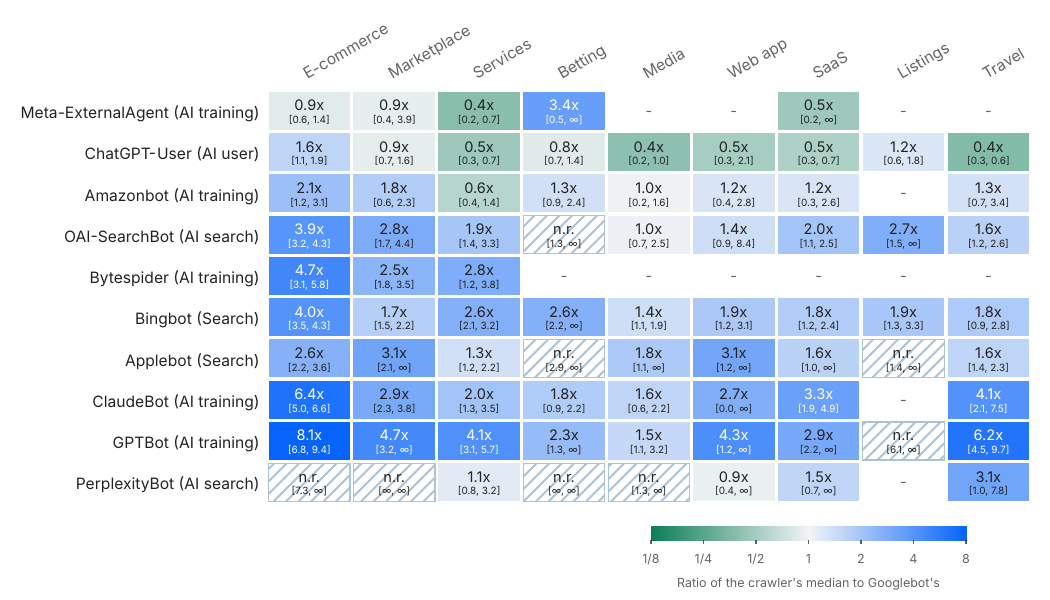}
\caption{\textbf{The gaps are largest on e-commerce sites, where Googlebot refetches fastest, and smallest on media sites.}
Each cell is the ratio of a crawler's median refetch time to Googlebot's on the same domain-months of one site type: blue where the crawler is slower, green where it is faster, light at parity, on the log scale of the legend at the bottom right; below each ratio, its 95\% bootstrap interval over accounts, with $\infty$ where it reaches beyond \curveDays{} days; hatched n.r. (no ratio): the crawler's curve does not reach one half within \curveDays{} days; a dash: fewer than 20 accounts. Site types as labelled by an automated classifier from each domain's homepage (Section~\ref{sec:summary}), on the \typeCoverage\% of paired domain-months it labelled, \typeAccounts{} accounts. Crawlers as named by their user agent.}
\label{fig:types}
\end{figure*}

\begin{figure*}[t]
\centering
\includegraphics[width=\textwidth]{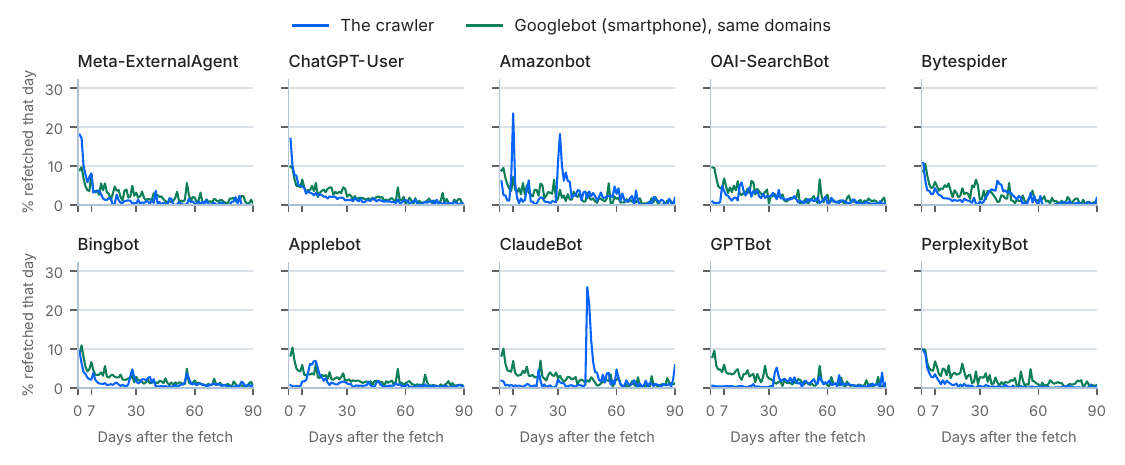}
\caption{\textbf{ClaudeBot comes back on a cycle of about \hazardPeakDayClaudeBot{} days; most other crawlers show no cycle.}
Each panel is one crawler: of the pages it had not yet fetched again, the share it fetched again on day $k$ after the initial fetch, for $k$ from 1 to \curveDays{} (blue), and Googlebot's on the same domain-months (green), read off the typical curves of Figure~\ref{fig:curve}. Panels ordered as in Figure~\ref{fig:times}; crawlers as named by their user agent.}
\label{fig:hazard}
\end{figure*}

The training crawlers and the user fetcher ChatGPT-User reach an AI answer by other routes than Googlebot's index (Section~\ref{sec:prelim}), so for them Googlebot's time is a yardstick, not a standard they should meet.

\paragraph{Training crawlers.}
For a training crawler, a long refetch time is expected (Section~\ref{sec:prelim}), and three of them show it.
Requests identifying as GPTBot had refetched half of their pages after \timeGPTBot{} days (\timeLoGPTBot{} to \timeHiGPTBot{}, \accGPTBot{} accounts) and those identifying as ClaudeBot after \timeClaudeBot{} days (\timeLoClaudeBot{} to \timeHiClaudeBot{}, \accClaudeBot{} accounts), against \timeGoogleGPTBot{} and \timeGoogleClaudeBot{} days for Googlebot.
Besides PerplexityBot's, these are the largest gaps in the study: \ratioGPTBot{} and \ratioClaudeBot{} times Googlebot's median, with GPTBot the slower one on \slowerPctGPTBot\% of accounts and ClaudeBot on \slowerPctClaudeBot\% (both \pSignTextGPTBot).
ByteDance's Bytespider is slower too, though less so: it took \timeBytespider{} days, \ratioBytespider{} times Googlebot's median (interval \ratioLoBytespider{} to \ratioHiBytespider), and was the slower one on \slowerPctBytespider\% of accounts (\pSignTextBytespider).
The other two training crawlers do not behave this way: Amazonbot took \timeAmazonbot{} days and Meta-ExternalAgent \timeMetaExternalAgent{}, against \timeGoogleMetaExternalAgent{} for Googlebot on Meta-ExternalAgent's domains.
Meta-ExternalAgent is significantly faster than Googlebot (ratio \ratioMetaExternalAgent, interval \ratioLoMetaExternalAgent{} to \ratioHiMetaExternalAgent), while Amazonbot's median does not differ significantly from Googlebot's (interval \ratioLoAmazonbot{} to \ratioHiAmazonbot), although Amazonbot was the slower one on a small majority of accounts (\slowerPctAmazonbot\%, \pSignTextAmazonbot).
Meta and Amazon also document uses besides training for these crawlers (Table~\ref{tab:crawlers}), which may explain part of the difference; our logs cannot tell which use a request served.
Therefore, ``training crawlers refetch slowly'' holds for OpenAI's, Anthropic's and ByteDance's, not for the type as a whole.
This extends Cloudflare's finding on breadth (Section~\ref{sec:prelim}): on the same domains, Googlebot also comes back to the pages it has seen far sooner.

\paragraph{User fetcher.}
Requests identifying as ChatGPT-User had refetched half of their pages after \timeChatGPTUser{} days (\timeLoChatGPTUser{} to \timeHiChatGPTUser{}, \accChatGPTUser{} accounts), against \timeGoogleChatGPTUser{} for Googlebot on the same domains, so it is slightly faster, and significantly so (ratio \ratioChatGPTUser, interval \ratioLoChatGPTUser{} to \ratioHiChatGPTUser; slower on only \slowerPctChatGPTUser\% of accounts, \pSignTextChatGPTUser).
This number does not mean what the same number means for Googlebot.
Googlebot follows a crawl schedule: Google decides when to come back to a page, and the time it takes is a choice about how fresh to keep its index.
ChatGPT-User has no schedule: every fetch starts from a user's prompt (Section~\ref{sec:prelim}), so it fetches a page again only when another prompt leads ChatGPT to the same page.
Its refetch time therefore measures how often users' prompts need a page, which follows the page's popularity among ChatGPT's users, not a decision by OpenAI about freshness.
That its time beats Googlebot's may have a simple reason: the pages it fetched in a month are, by construction, pages users were asking about, and a page that drew one prompt is likely to draw another; our logs cannot test this, since they hold no prompts.
This should not be interpreted as OpenAI keeping its copy of a page as fresh as Google does: a page no user asks about is never fetched by ChatGPT-User, and our logs hold no pages that a crawler did not fetch.

\begin{summarybox}\textbf{Summary.} Whether a training crawler refetches slowly depends on its operator, not on its type: OpenAI's and Anthropic's crawlers need one and a half to two months to come back to half of their pages, and ByteDance's about a month, while Meta's and Amazon's keep pace with Googlebot. ChatGPT-User comes back slightly faster than Googlebot, but because users ask about the same pages again, not because OpenAI keeps its copies fresh.
\end{summarybox}

\subsection{Refetch curves and refetch schedules}\label{sec:res-curve}

The median is one point on the refetch curve, so Figure~\ref{fig:curve} plots the whole curve, from one day to \curveDays{} days.
We see that Googlebot refetches early: on OAI-SearchBot's domains, it had fetched \oneWGoogleOAISearchBot\% of its pages again within a week and \oneMonthGoogleOAISearchBot\% within 30 days, against \oneWOAISearchBot\% and \oneMonthOAISearchBot\% for OAI-SearchBot.
PerplexityBot refetched \oneWPerplexityBot\% of its pages within a week, but its curve hardly rises after that (\threeMonthsPerplexityBot\% within 90 days), so it comes back to part of its pages within days and to the rest hardly at all.
GPTBot and ClaudeBot had fetched only \oneMonthGPTBot\% and \oneMonthClaudeBot\% of their pages again within 30 days, but \threeMonthsGPTBot\% and \threeMonthsClaudeBot\% within 90: they come back to most of their pages, but late.
The quartiles show the same spread: Googlebot had fetched a quarter of its pages again within \timeGoogleQoneOAISearchBot{} days and three quarters within \timeGoogleQthreeOAISearchBot{} on OAI-SearchBot's domains, while OAI-SearchBot needed \timeQoneOAISearchBot{} days for a quarter and \timeQthreeOAISearchBot{} for three quarters.

Figure~\ref{fig:hazard} shows the refetch schedules, the days on which the crawlers come back, through the daily hazard (Section~\ref{sec:summary}).
ClaudeBot follows the clearest cycle in our data: of its pages still waiting on day \hazardPeakDayClaudeBot, it fetched \hazardPeakClaudeBot\% again on that day alone, and \hazardAroundClaudeBot\% of all its pages were refetched in the five days around it, more than in its whole first month.
This explains both its median and its narrow interval (\timeLoClaudeBot{} to \timeHiClaudeBot{} days): on a typical site, half of its pages are reached on the same days of its cycle.
Amazonbot shows peaks after one week (\hazardPeakAmazonbot\% on day \hazardPeakDayAmazonbot) and after one month (\hazardSecondAmazonbot\% on day \hazardSecondDayAmazonbot), and Applebot after about two weeks (\hazardPeakApplebot\% on day \hazardPeakDayApplebot).
GPTBot has no clear cycle: its highest hazard, \hazardPeakGPTBot\% on day \hazardPeakDayGPTBot, is a fifth of ClaudeBot's peak.
The other crawlers, Googlebot included, have their highest hazard on the day after a fetch, and lower ones after it.
This does not mean that they refetch most of their pages within days: within a week, Googlebot had refetched \oneWGoogleOAISearchBot\% of its pages, PerplexityBot \oneWPerplexityBot\% and Bingbot \oneWBingbot\%.
It shows only that they come back to some pages daily and to the others far less often (Section~\ref{sec:summary}).

\begin{summarybox}\textbf{Summary.} ClaudeBot returns to a site's pages about once every \hazardPeakDayClaudeBot{} days, which sets its median whatever the site's size. The other crawlers show no cycle this clear: most refetch some pages on the day after a fetch and the rest far later, and GPTBot spreads its refetches over its second and third months.
\end{summarybox}

\subsection{Refetch times per account and site size}\label{sec:res-robust}

A pooled median could hide that a gap rests on a few customers, or on one kind of site.
Figure~\ref{fig:accounts} therefore shows the gap account by account: for each account, the ratio of its own median refetch time for the crawler to Googlebot's on the same domains.
We see that the median account has a gap at least as large as the pooled one: \accQfiftyOAISearchBot{} for OAI-SearchBot, \accQfiftyClaudeBot{} for ClaudeBot and \accQfiftyGPTBot{} for GPTBot.
The spread is wide, since each account's median rests on its own few domains: for OAI-SearchBot, the middle half of the accounts lies between \accQtwentyfiveOAISearchBot{} and \accQseventyfiveOAISearchBot{} times Googlebot's median.
Still, the direction holds: OAI-SearchBot was slower on \slowerPctOAISearchBot\% of accounts, ClaudeBot on \slowerPctClaudeBot\% and GPTBot on \slowerPctGPTBot\%, while Meta-ExternalAgent was slower on only \slowerPctMetaExternalAgent\%.
Therefore, the gaps of Sections~\ref{sec:res-search} and~\ref{sec:res-other} describe most customers, not a few.

Figure~\ref{fig:size} splits the domain-months by size.
We see that almost every crawler takes longer on a larger site, Googlebot included (from \sizeSmallGoogleOAISearchBot{} days on small sites to \sizeLargeGoogleOAISearchBot{} on large ones, on OAI-SearchBot's domains).
This is expected, since a crawler that fetches a set number of pages from a site a day takes longer to get round a larger site.
The AI search crawlers and GPTBot slow down more: OAI-SearchBot took \sizeSmallOAISearchBot{} days on small sites and \sizeLargeOAISearchBot{} on large ones, PerplexityBot refetched as fast as Googlebot on small sites (\sizeSmallPerplexityBot{} days against \sizeSmallGooglePerplexityBot) but did not reach one half within \curveDays{} days on large ones, and GPTBot took \sizeSmallGPTBot{} days on small sites and more than \curveDays{} on large ones.
This can be attributed, at least in part, to a smaller crawl budget per site: the larger the site, the more a smaller budget shows.
Our logs cannot test this directly, since they do not show how a crawler chooses its pages.
ClaudeBot is the exception: it took \sizeSmallClaudeBot{} days on small sites and \sizeLargeClaudeBot{} on large ones, so its gap shrinks as Googlebot slows down (\sizeSmallRatioClaudeBot{} to \sizeLargeRatioClaudeBot{} times Googlebot's median).
This is what a fixed cycle predicts, which ClaudeBot follows (Section~\ref{sec:res-curve}): a crawler that comes back to a whole site every \hazardPeakDayClaudeBot{} days or so takes that long whatever the site's size.

\begin{summarybox}\textbf{Summary.} The gaps are not the work of a few customers: OAI-SearchBot, ClaudeBot and GPTBot were slower than Googlebot on most accounts (GPTBot on \slowerPctGPTBot\%), and on small and large sites alike. On large sites, the AI search crawlers and GPTBot fall further behind, while ClaudeBot keeps its cycle whatever the size.
\end{summarybox}

\subsection{Robustness to settings, new pages and time}\label{sec:res-variants}

\begin{table*}[t]
\centering\small
\caption{\textbf{Under every variant, the AI search crawlers and OpenAI's and Anthropic's training crawlers stay slower than Googlebot; Meta-ExternalAgent and ChatGPT-User stay faster except on pages new to the crawler.}
The ratio of each crawler's median refetch time to Googlebot's on the same domain-months, under the default configuration (Table~\ref{tab:config}) and under ten variants that each change one setting, \periodStart{} to \pooledLastMonth; $\infty$: the crawler's curve does not reach one half within \curveDays{} days. Crawlers as named by their user agent.}
\label{tab:variants}
\setlength{\tabcolsep}{3pt}\small
\begin{tabular*}{\textwidth}{@{}l@{\extracolsep{\fill}}rrrrr@{}}
\toprule
Variant & OAI-SearchBot & ChatGPT-User & Meta-ExternalAgent & ClaudeBot & GPTBot \\
\midrule
Default (Table~\ref{tab:config}) & \ratioOAISearchBot & \ratioChatGPTUser & \ratioMetaExternalAgent & \ratioClaudeBot & \ratioGPTBot \\
\midrule
Crawler and Googlebot 500+ requests & \robReqFiveHundredRatioOAISearchBot & \robReqFiveHundredRatioChatGPTUser & \robReqFiveHundredRatioMetaExternalAgent & \robReqFiveHundredRatioClaudeBot & \robReqFiveHundredRatioGPTBot \\
Crawler and Googlebot 2{,}000+ requests & \robReqTwoThousandRatioOAISearchBot & \robReqTwoThousandRatioChatGPTUser & \robReqTwoThousandRatioMetaExternalAgent & \robReqTwoThousandRatioClaudeBot & \robReqTwoThousandRatioGPTBot \\
Crawler and Googlebot 5{,}000+ requests & \robReqFiveThousandRatioOAISearchBot & \robReqFiveThousandRatioChatGPTUser & \robReqFiveThousandRatioMetaExternalAgent & \robReqFiveThousandRatioClaudeBot & \robReqFiveThousandRatioGPTBot \\
Crawler 300+ pages & \robPagesThreeHundredRatioOAISearchBot & \robPagesThreeHundredRatioChatGPTUser & \robPagesThreeHundredRatioMetaExternalAgent & \robPagesThreeHundredRatioClaudeBot & \robPagesThreeHundredRatioGPTBot \\
Crawler 1{,}000+ pages & \robPagesThousandRatioOAISearchBot & \robPagesThousandRatioChatGPTUser & \robPagesThousandRatioMetaExternalAgent & \robPagesThousandRatioClaudeBot & \robPagesThousandRatioGPTBot \\
Accounts 100{,}000+ requests & \robAccountHundredThousandRatioOAISearchBot & \robAccountHundredThousandRatioChatGPTUser & \robAccountHundredThousandRatioMetaExternalAgent & \robAccountHundredThousandRatioClaudeBot & \robAccountHundredThousandRatioGPTBot \\
First paired month per account & \robFirstMonthRatioOAISearchBot & \robFirstMonthRatioChatGPTUser & \robFirstMonthRatioMetaExternalAgent & \robFirstMonthRatioClaudeBot & \robFirstMonthRatioGPTBot \\
Pages with only 2xx requests & \robTwoXXRatioOAISearchBot & \robTwoXXRatioChatGPTUser & \robTwoXXRatioMetaExternalAgent & \robTwoXXRatioClaudeBot & \robTwoXXRatioGPTBot \\
Page includes parameter names & \robQueryKeysRatioOAISearchBot & \robQueryKeysRatioChatGPTUser & \robQueryKeysRatioMetaExternalAgent & \robQueryKeysRatioClaudeBot & \robQueryKeysRatioGPTBot \\
Pages new to the crawler & \robNewPagesRatioOAISearchBot & \robNewPagesRatioChatGPTUser & \robNewPagesRatioMetaExternalAgent & \robNewPagesRatioClaudeBot & \robNewPagesRatioGPTBot \\
\bottomrule
\end{tabular*}
\end{table*}

A result could rest on the settings of Table~\ref{tab:config} rather than on the crawlers.
Table~\ref{tab:variants} therefore repeats the comparison under ten variants, each of which changes one setting: (a) stricter and looser request and page thresholds for the pairing (Section~\ref{sec:pairing}), (b) a stricter rule for an active account, (c) only each account's first paired month, so that no account and no page counts more than once, (d) only the pages whose every request in the month succeeded, since \nonTwoxxAllOAISearchBot\% of OAI-SearchBot's requests and \nonTwoxxAllGPTBot\% of GPTBot's got a response other than a success (2xx), against \nonTwoxxAllBingbot\% of Bingbot's, (e) a page that is its path plus its query parameter names, and, (f) only the pages new to the crawler, where each page enters in the first month in which the crawler fetched it, from May 2025 on, so that six months of data show it had not been fetched before.

We see that under the nine settings other than new pages the gaps keep their direction and roughly their size: OAI-SearchBot took \robRatioMinOAISearchBot{} to \robRatioMaxOAISearchBot{} times as long as Googlebot, ClaudeBot \robRatioMinClaudeBot{} to \robRatioMaxClaudeBot{} times and GPTBot \robRatioMinGPTBot{} to \robRatioMaxGPTBot{} times, and Meta-ExternalAgent and ChatGPT-User stayed faster than Googlebot.
On pages new to the crawler, every crawler was slower, Googlebot included: it took \robNewPagesGoogleMin{} to \robNewPagesGoogleMax{} days instead of \timeGoogleOAISearchBot, as a crawler may come back to a page it has just found on a different rhythm than to one it knows.
The gaps still held for OAI-SearchBot (\robNewPagesRatioOAISearchBot{} times as long as Googlebot) and ClaudeBot (\robNewPagesRatioClaudeBot{} times), and GPTBot did not refetch half of its new pages within \curveDays{} days, while Meta-ExternalAgent and ChatGPT-User, faster than Googlebot on known pages, were slower on new ones (\robNewPagesRatioMetaExternalAgent{} and \robNewPagesRatioChatGPTUser{} times as long).
The gaps also hold over time: split into six-month cohorts by the month of the initial fetch, OAI-SearchBot was significantly slower than Googlebot in \halfSlowerOAISearchBot{} of the \halfNOAISearchBot{} cohorts, ClaudeBot in \halfSlowerClaudeBot{} of \halfNClaudeBot{} and GPTBot in \halfSlowerGPTBot{} of \halfNGPTBot, with OAI-SearchBot's ratio between \halfRatioMinOAISearchBot{} and \halfRatioMaxOAISearchBot.

\begin{summarybox}\textbf{Summary.} The gaps do not depend on how we chose the sites, on counting a page in more than one month, or on the period: under every variant and in every six-month cohort, OAI-SearchBot, ClaudeBot and GPTBot stayed slower than Googlebot.
\end{summarybox}

\subsection{Refetch times by site type}\label{sec:res-type}

Figure~\ref{fig:types} splits the domain-months by site type.
We see that Googlebot refetches fastest on e-commerce sites (\typeEcommerceGoogleOAISearchBot{} days on OAI-SearchBot's domains), and that this is where the gaps are largest: OAI-SearchBot took \typeEcommerceOAISearchBot{} days, \typeEcommerceRatioOAISearchBot{} times Googlebot's median, ClaudeBot \typeEcommerceRatioClaudeBot{} times and GPTBot \typeEcommerceRatioGPTBot{} times.
On media sites (news and other content publishers), Googlebot is slower (\typePublisherGoogleOAISearchBot{} days), and OAI-SearchBot keeps up with it (\typePublisherOAISearchBot{} days).
The gap is significant on \typeSlowerOAISearchBot{} of the \typeNOAISearchBot{} site types with 20 or more accounts for OAI-SearchBot, \typeSlowerClaudeBot{} of \typeNClaudeBot{} for ClaudeBot and \typeSlowerGPTBot{} of \typeNGPTBot{} for GPTBot.
The e-commerce gaps do not rest on uncertain labels: with only the labels the classifier gave with a confidence of 9 or more (\typeNineCoverage\% of the paired domain-months), OAI-SearchBot took \typeNineEcommerceRatioOAISearchBot{} times as long as Googlebot on e-commerce sites and GPTBot \typeNineEcommerceRatioGPTBot{} times.
This should not be interpreted as AI crawlers favoring media sites: the split shows where Googlebot is fast, and a media site differs from a shop in more than its type (its size, how often its pages change, how many new pages it adds).
\begin{summarybox}\textbf{Summary.} The gaps are largest on e-commerce sites, where Googlebot comes back fastest and a shop's prices and stock can wait longest, relative to Google, for the AI crawlers to fetch the page again. On media sites, OAI-SearchBot keeps up with Googlebot.
\end{summarybox}

\subsection{The effect of spoofed traffic}\label{sec:res-checks}

Spoofed requests are mixed into every crawler's numbers, and prerender.io is the one site where we can check them.
There, requests naming the crawlers of this study were spoofed far more often than those naming smartphone Googlebot (\edgeSpoofedGooglebotSmartphone\%), from \edgeSpoofedClaudeBot\% for ClaudeBot to \edgeSpoofedGPTBot\% for GPTBot.
prerender.io is a site people probe on purpose, so we read these rates as an upper bound for customer sites.

We compared, for each crawler, how often spoofed and real requests asked for a page on two or more days.
The two OpenAI crawlers stand out: spoofers came back to their pages far more often than the real crawlers, for \edgeRefetchedGPTBotSpoofed\% of the pages that spoofed requests naming GPTBot asked for, against \edgeRefetchedGPTBotVerified\% for real GPTBot, and \edgeRefetchedOAISearchBotSpoofed\% against \edgeRefetchedOAISearchBotVerified\% for OAI-SearchBot.
For the others the two behaved alike or the real crawler came back more often: Googlebot (\edgeRefetchedGooglebotSpoofed\% and \edgeRefetchedGooglebotVerified\%), ChatGPT-User (\edgeRefetchedChatGPTUserSpoofed\% and \edgeRefetchedChatGPTUserVerified\%) and ClaudeBot (\edgeRefetchedClaudeBotSpoofed\% and \edgeRefetchedClaudeBotVerified\%); PerplexityBot's spoofers came back somewhat more often (\edgeRefetchedPerplexityBotSpoofed\% against \edgeRefetchedPerplexityBotVerified\%).
Spoofers that behave like OpenAI's add refetches, so if they do the same on customer sites, the real OpenAI crawlers are slower than we measured: our times for them are lower bounds, and the gaps to Googlebot are at least as large as we report.
For Googlebot, ChatGPT-User and ClaudeBot this check shows no sign of extra refetches, and for PerplexityBot the difference is smaller; the bound below covers the opposite case.

The opposite kind of spoofer, which requests a page once and never again, would make a crawler look slower than it is.
We bound its effect by assuming that spoofers made up as large a share $s$ of a crawler's pages on customer sites as of its requests on prerender.io's main site (without the app, API and documentation subdomains, which people probe more), and never refetched.
Every refetch then belongs to the real crawler, and its median is the day by which the measured share not yet refetched falls to $(1 + s)/2$ rather than to one half; we apply the same bound to Googlebot.
Even then, real OAI-SearchBot took \timeOAISearchBotIfSpoofedMain{} days, GPTBot \timeGPTBotIfSpoofedMain{} and ClaudeBot \timeClaudeBotIfSpoofedMain{}, against \timeGoogleGPTBotIfSpoofedMain{} or fewer for real Googlebot, so their gaps remain.
PerplexityBot's gap would shrink to \timePerplexityBotIfSpoofedMain{} days against \timeGooglePerplexityBotIfSpoofedMain{}, so it depends on how much of its traffic on customer sites is spoofed.
Turned around, the same bound gives the share of one-time spoofers at which a crawler's gap would close, keeping Googlebot unadjusted, which favors closing it: \spoofBreakevenOAISearchBot\% of OAI-SearchBot's pages, \spoofBreakevenClaudeBot\% of ClaudeBot's and \spoofBreakevenGPTBot\% of GPTBot's, against spoofed shares of \edgeSpoofedMainOAISearchBot\%, \edgeSpoofedMainClaudeBot\% and \edgeSpoofedMainGPTBot\% of their requests on prerender.io's main site, a site people probe on purpose.
For PerplexityBot the share is \spoofBreakevenPerplexityBot\%, below its \edgeSpoofedMainPerplexityBot\% there.

\begin{summarybox}\textbf{Summary.} Spoofers came back to their pages far more often than the real OpenAI crawlers, so our times for OAI-SearchBot and GPTBot are lower bounds: the real crawlers are at least this slow. Even if spoofers never came back, the gaps of OpenAI's and Anthropic's crawlers would remain.
\end{summarybox}

\section{Guidelines for publishers}\label{sec:guidelines}

\begin{table}[t]
\centering\small
\caption{Guidelines for publishers. M: follows from our measurements; D: derived from the engines' documentation, not tested here.}
\label{tab:guidelines}
\setlength{\tabcolsep}{4pt}
\begin{tabularx}{\linewidth}{@{}>{\raggedright\arraybackslash}p{2.6cm}>{\raggedright\arraybackslash}X c@{}}
\toprule
Primary concern & What to do & Basis \\
\midrule
AI answers stay current & Keep the AI search and AI user crawlers allowed & M, D \\
\midrule
A change is urgent & Announce it, do not wait for a refetch & M, D \\
\midrule
What a model learns & Get the page right before its first fetch & D \\
\midrule
Was a change seen? & Look for a verified refetch in the logs & D \\
\bottomrule
\end{tabularx}
\end{table}

Based on our results, we provide the following guidelines for a publisher who wants AI answers to reflect its pages, summarized in Table~\ref{tab:guidelines}.
Each is marked \emph{measured} when it follows from our results, or \emph{derived} when it rests on the engines' documentation and was not tested here.
\begin{itemize}
  \item In the case of \textbf{keeping AI answers current}, keep OAI-SearchBot, PerplexityBot and ChatGPT-User allowed. \emph{Measured:} they come back within weeks or days, far sooner than GPTBot and ClaudeBot. \emph{Derived:} a site that blocks OAI-SearchBot is not shown in ChatGPT search answers, while GPTBot can be blocked on its own~\cite{openai26bots}.
  \item In the case of \textbf{an urgent change} (a price, a correction, a recall), announce it rather than wait for a refetch. \emph{Measured:} OAI-SearchBot took \timeOAISearchBot{} days to refetch half of its pages, against \timeGoogleOAISearchBot{} for Googlebot. \emph{Derived:} an accurate sitemap \texttt{lastmod} and IndexNow reach Google and Bing~\cite{google26sitemaps,bing25sitemaps,indexnow26faq}, though neither OpenAI nor Perplexity documents that it reads them; for ChatGPT, a business can also keep its details and products current in ChatGPT's Business Hub~\cite{openai26business}.
  \item In the case of \textbf{what a model learns from a page}, get the page right before it is first fetched. \emph{Derived:} GPTBot took \timeGPTBot{} days and ClaudeBot \timeClaudeBot{} to fetch half of their pages again, and \threeMonthsNotGPTBot\% of GPTBot's pages had not been fetched again after three months, so a page may be held in its first version for months; our data cannot show which version a model learns from.
  \item In the case of \textbf{knowing whether a change was seen}, look in the site's own logs for a refetch since the change, from an IP address in the operator's published ranges. \emph{Derived:} a crawler that has not fetched the page since cannot have the new version, and many requests that name a crawler are spoofed (Section~\ref{sec:res-checks}).
\end{itemize}
These guidelines were obtained on Prerender customer domains where both the crawler and Googlebot are busy, from November 2024 to October 2026.

\FloatBarrier\section{Conclusions}\label{sec:concl}

We considered the problem of how long a crawler takes to fetch a page again, and measured it for ten crawlers against smartphone Googlebot on the same Prerender customer domains over \nMonths{} months, with a measurement that (a) holds the site and the month fixed, and (b) follows each page across months, counting pages not yet refetched.
Our evaluation revealed that OAI-SearchBot took \timeOAISearchBot{} days to refetch half of its pages, against \timeGoogleOAISearchBot{} for Googlebot, and PerplexityBot more than \curveDays.
Among the training crawlers, ClaudeBot took \timeClaudeBot{} days and GPTBot \timeGPTBot, while Meta's and Amazon's crawlers kept pace with Googlebot.
These gaps are significant, hold on most accounts and on sites of every size, and are largest on e-commerce sites.

We conclude that a change to a page can take weeks longer to reach AI search indexes than to reach Google's, and one and a half to two months to reach OpenAI's and Anthropic's training crawlers, which matters to every publisher whose prices, stock or facts change.

\paragraph{Limitations and next steps.}
Crawler identity rests on the user agent: crawlers can also be told apart by how they behave~\cite{jacob12}, but our data hold only the claim, and spoofing makes our times for OpenAI's crawlers lower bounds (Section~\ref{sec:res-checks}); only client IP addresses on customer sites could settle how much.
A refetch shows that a crawler fetched a page again, not that the system behind it took up the change, and a change made between two visits waits less than a whole refetch time.
Only crawlers that customers forward to Prerender appear, only domains where both the crawler and Googlebot are busy enter, and a page is a path; counting its parameter names or only successful fetches changes no order.
A request that a customer's CDN answers from its own cache never reaches Prerender, so a refetch can go unseen and refetch times look longer; Googlebot meets the same caches on the same domains, which should limit the effect on the gaps, but we cannot measure it.
Requests for \texttt{robots.txt} do not reach Prerender either (our data hold \robotsRequests{} for \qkeysMonth), so we do not see the crawling rules a site sets, which earlier studies of \texttt{robots.txt} examined~\cite{sun07,kolay08}.
The four newer crawlers can be measured with the same queries once they have a longer history (Section~\ref{sec:prelim}).
The study was chosen after exploring October 2026; next, the same queries run unchanged on November 2026, which no part of this study has used, and a further study can test whether announcing a change makes the AI search crawlers refetch sooner.

\paragraph{Conflict of interest.}
The authors work for Prerender, a company that sells server-side rendering, and so have a commercial interest in understanding how crawlers behave.

\bibliographystyle{plainurl}
\bibliography{refs}

\end{document}